\documentclass[11pt]{article}
\usepackage[T1]{fontenc}
\usepackage{lmodern}
\usepackage[a4paper,margin=20mm]{geometry}
\usepackage{amsmath,amssymb,amsthm,mathtools,mathrsfs}
\usepackage{microtype,booktabs,array,enumitem,capt-of,needspace,etoolbox}
\usepackage{tikz}
\usetikzlibrary{arrows.meta,decorations.pathreplacing,calc,positioning}
\usepackage{tikz-cd}
\usepackage[colorlinks=true,linkcolor=blue!60!black,citecolor=green!40!black,urlcolor=blue!60!black,bookmarksnumbered=true]{hyperref}
\usepackage[nameinlink,capitalise]{cleveref}
\hypersetup{
  bookmarksdepth=2,linktoc=all,
  pdftitle={Asymptotically optimal sequential unitary transposition},
  pdfauthor={Dmitry Grinko, Seiseki Akibue, Michał Studziński, Satoshi Yoshida, Mio Murao, Maris Ozols}
}
\numberwithin{equation}{section}
\allowdisplaybreaks

\newtheorem{theorem}{Theorem}[section]
\newtheorem{lemma}[theorem]{Lemma}

\theoremstyle{definition}
\newtheorem{definition}[theorem]{Definition}

\newtheorem{example}[theorem]{Example}
\theoremstyle{remark}

\newcommand{\CC}{\mathbb{C}}
\newcommand{\RR}{\mathbb{R}}
\newcommand{\U}{\mathrm{U}}

\newcommand{\Y}{\mathbb{Y}}

\newcommand{\SYT}{\operatorname{SYT}}

\newcommand{\Tr}{\operatorname{Tr}}

\newcommand{\diag}{\operatorname{diag}}

\newcommand{\e}{\mathbf{e}}
\newcommand{\nmin}{n_{\min}}
\newcommand{\ket}[1]{|#1\rangle}
\newcommand{\bra}[1]{\langle #1|}
\newcommand{\braket}[2]{\langle #1|#2\rangle}
\newcommand{\proj}[1]{|#1\rangle\!\langle #1|}
\newcommand{\dket}[1]{|#1\rangle\!\rangle}

\newcommand{\dbraket}[2]{\langle\!\langle #1|#2\rangle\!\rangle}
\newcommand{\dproj}[1]{|#1\rangle\!\rangle\!\langle\!\langle #1|}

\makeatletter
\@for\ui@env:={theorem,lemma,proposition,corollary,definition,problem,remark,example}\do{%
  \edef\ui@tmp{\noexpand\AddToHook{env/\ui@env/begin}{\noexpand\crefalias{theorem}{\ui@env}}}\ui@tmp}
\makeatother
\crefname{problem}{Problem}{Problems}

\newcommand{\hook}{\operatorname{hook}}         % hook length: \hook_\lambda(b)
\newcommand{\CG}{\mathrm{CG}}                   % Clebsch--Gordan transform
\newcommand{\dCG}{\mathrm{dCG}}                 % dual Clebsch--Gordan transform
\newcommand{\ncl}{n_{\mathrm{clean}}}           % least query count of a clean exact circuit
\newcommand{\Fopt}{F^\star}                     % optimal fidelity: \Fopt_{n,d}
\newcommand{\Sw}{S}                             % Young swap: \Sw_g
\AddToHook{env/conjecture/begin}{\crefalias{theorem}{conjecture}}
\crefname{conjecture}{Conjecture}{Conjectures}

\usepackage{quantikz}

\newcommand{\reg}[1]{\mathsf{#1}}
\newcommand{\nclean}{\ncl}
\newcommand{\W}{\mathcal W}
\newcommand{\BL}[1]{\mathscr B_L^{(#1)}}
\newcommand{\BR}[1]{\mathscr B_R^{(#1)}}
\newcommand{\Sym}{\operatorname{Sym}}
\renewcommand{\Fopt}{f^\star}

\colorlet{invMuted}{black!65}
\colorlet{invGrid}{black!40}
\definecolor{invAccent}{HTML}{315F96}
\definecolor{invMark}{HTML}{9FBDDE}
\definecolor{invContrast}{HTML}{F4D99C}
\tikzset{
  inv figure/.style={font=\footnotesize,line join=round,line cap=round},
  inv cell/.style={draw=black,fill=white,line width=.42pt},
  inv marked/.style={inv cell,fill=invMark},
  inv secondary/.style={inv cell,fill=invContrast},
  inv open/.style={inv cell,fill=black!6,line width=.5pt,dash pattern=on 2pt off 1.15pt},
  inv arrow/.style={-{Stealth[length=4pt,width=3.7pt]},draw=black,line width=.55pt}
}
\newcommand{\InvDiagram}[1]{%
  \foreach \iw [count=\ir] in {#1}{%
    \foreach \ic in {1,...,\iw}{\draw[inv cell] (\ic-1,1-\ir) rectangle ++(1,-1);}}}
\newcommand{\InvCell}[4]{%
  \draw[#1] (#3-1,1-#2) rectangle ++(1,-1);
  \node[inner sep=0pt] at (#3-.5,.5-#2) {#4};}

\newcommand{\InvCircuitStyle}{%
  \tikzset{operator/.append style={fill=white,draw=black},
           inv query/.style={fill=invMark!60,draw=black},
           circle phase/.append style={draw=black,fill=black}}}

\title{\vspace{-1.5em}Asymptotically optimal sequential unitary transposition}
\author{%
  Dmitry Grinko\textsuperscript{1,2,3,}\thanks{Corresponding author (\href{mailto:d.grinko@uva.nl}{\texttt{d.grinko@uva.nl}}).}
  \qquad Seiseki Akibue\textsuperscript{4,5} \qquad Michał Studziński\textsuperscript{6}\\[0.3em]
  Satoshi Yoshida\textsuperscript{7} \qquad Mio Murao\textsuperscript{7,8} \qquad Maris Ozols\textsuperscript{1,2,3}\\[0.6em]
  {\small%
  \begin{tabular}{@{}c@{}}
    \textsuperscript{1}\,QuSoft, Amsterdam, The Netherlands\\
    \textsuperscript{2}\,Institute for Logic, Language and Computation, University of Amsterdam, The Netherlands\\
    \textsuperscript{3}\,Korteweg-de Vries Institute for Mathematics, University of Amsterdam, The Netherlands\\
    \textsuperscript{4}\,NTT Communication Science Laboratories, NTT, Inc., Japan\\
    \textsuperscript{5}\,NTT Research Center for Theoretical Quantum Information, NTT, Inc., Japan\\
    \textsuperscript{6}\,International Centre for Theory of Quantum Technologies, University of Gdańsk, Poland\\
    \textsuperscript{7}\,Department of Physics, Graduate School of Science, The University of Tokyo, Japan\\
    \textsuperscript{8}\,Trans-Scale Quantum Science Institute, The University of Tokyo, Japan
  \end{tabular}}}
\date{}

\begin{document}
\begingroup
\hypersetup{hidelinks}
\maketitle
\vspace{-1.5em}
\endgroup
\setlength{\abovedisplayskip}{7pt plus 2pt minus 3pt}
\setlength{\belowdisplayskip}{7pt plus 2pt minus 3pt}
\setlength{\abovedisplayshortskip}{0pt plus 2pt}
\setlength{\belowdisplayshortskip}{5pt plus 2pt minus 2pt}

% !TEX root = ../main.tex
\begin{abstract}
How many forward queries to an unknown $d$-dimensional unitary are needed to implement its transpose?
We prove that exact deterministic transposition requires $(1/4+o(1))d\ln d$ sequential queries.
Resetting all auxiliary registers raises the minimum to $(1/2+o(1))d\ln d$.
Every fixed positive Haar-average entanglement fidelity has the same leading cost as exact transposition.
And with a fixed fraction fewer queries, the optimal fidelity decays polynomially in $d$.
We optimize over probability flows on Young diagrams with one marked cell.
To construct an exact circuit we build a flow backward, removing one column at a time.
For the matching lower bound we assign each marked diagram a potential whose expectation cannot increase under a query.
\end{abstract}

\setcounter{tocdepth}{2}
\begingroup
\hypersetup{hidelinks}
% Keep the full contents and corresponding-author footnote on the title page.
\small
\makeatletter
\patchcmd{\l@section}{1.0em}{.35em}{}{}
\makeatother
\tableofcontents
\endgroup

\suppressfloats[t]
% !TEX root = ../main.tex
\section{Introduction}\label{short:intro}

Given a circuit for $U$, we can implement $U^{\mathsf T}$ by transposing its gates in reverse order.
With only forward access to an unknown $U$, we must synthesize its transpose from repeated calls.
One call already prepares the state $(I\otimes U^{\mathsf T})\ket\Phi=(U\otimes I)\ket\Phi$, where $\ket\Phi=d^{-1/2}\sum_{a=1}^d\ket{a,a}$.
Teleporting through this state gives the desired gate for one Bell outcome, of probability $1/d^2$.
Even with $n$ parallel calls the optimal uniform success probability is only $n/(n+d^2-1)$~\cite[Theorem~2]{QDSSM2019probabilistic}.

A sequential circuit can process the output of one call before making the next.
For qubits, four calls are necessary and sufficient~\cite{YSM2023qubit,OYM2025lower}, since $YU^{\mathsf T}Y=\det(U)U^\dagger$ for the Pauli matrix $Y$.
For qutrits, Grinko et al.~\cite{GYMO2025sequential} found numerical evidence for a seven-query circuit and Chen~\cite{Chen2026catalytic} gave a construction.
For $d\geq3$, Odake, Yoshida and Murao~\cite[Corollary~3 and subsequent discussion]{OYM2025lower} proved a lower bound of $d+3$ and obtained an $O(d^2)$ upper bound by adapting the inversion algorithm of Chen et al.~\cite{CMLZW2024qura}.
\begin{center}
\emph{How many sequential queries does transposition require, and how much does approximation save?}
\end{center}
We show that exact transposition and any fixed positive fidelity have the same leading cost $\tfrac14 d\ln d$.

\subsection{Our results}

The same circuit must implement $U^{\mathsf T}$ for every $U\in\U(d)$ and every input, including inputs entangled with a reference.
We allow arbitrary finite memory and count all calls, including those made before the input arrives.
Write $\nmin(d)$ for the minimum query count for exact deterministic transposition and $\nclean(d)$ for the minimum when the circuit must also reset its memory.
To measure approximation, we apply the circuit to half of $\ket\Phi$ and test the output against $\ket{\Phi_U}=(I\otimes U^{\mathsf T})\ket\Phi$.
Let $\Fopt_{n,d}$ be the optimal probability of passing this test, averaged over Haar-random $U$, and let $n_f(d)$ be the least $n$ for which $\Fopt_{n,d}\geq f$.
In particular, $n_1(d)=\nmin(d)$.

\begin{theorem}[Query complexity of sequential transposition]\label{short:main}
For every fixed $0<f\leq1$, as $d\to\infty$,
\begin{equation}\label{short:counts}
 \boxed{\displaystyle n_f(d)=\tfrac14 d\ln d+O_f\bigl(d(\ln d)^{1/3}\bigr),\qquad
 \nclean(d)=\tfrac12 d\ln d+O\bigl(d(\ln d)^{1/3}\bigr).}
\end{equation}
For fixed $0<c<1/4$ and $n\leq c\,d\ln d$, we have $\Fopt_{n,d}\leq d^{-(1-2\sqrt c)^2+o(1)}$.
\end{theorem}

Resetting the memory therefore doubles the leading cost.
In dimension three the two exact minima are seven and ten.
\Cref{short:finite:table} gives $\nmin(d)$ through $d=63$ and $\nclean(d)$ through $d=591$.

For $n\sim c\,d\ln d$ the optimal fidelity tends to zero if $0<c<1/4$ and is eventually one if $c>1/4$, since we may spend surplus queries on a separate register.
The leading cost $\tfrac14d\ln d$ also holds for any fixed error $\epsilon<1$ in half the diamond norm, uniformly in $U$.
Indeed, the test on $\ket\Phi$ then succeeds with probability at least $1-\epsilon$, and the upper bound is exact.

We prove \cref{short:main} by expressing $\Fopt_{n,d}$ as a maximum over probability flows on Young diagrams with one marked cell (\cref{short:cuts}).
A query adds a cell, and the two orders of adding it and the marked cell can interfere.
For the upper bound we work backward from the desired output, removing one column at a time (\cref{short:upper}).
Each full column contributes $d$ to the total query count.
For most columns, the distribution of marks shifts by nearly four units on a logarithmic scale.
A clean circuit must cover $2\ln d$ units, whereas a circuit that may discard its memory can start halfway.
For the lower bound we construct a potential on marked diagrams and show that its expectation cannot increase under a query (\cref{short:lower}).
This gives the same limit of four units per $d$ queries even when many columns grow at once.
\Cref{short:notation,short:gram} give the representation theory and the derivation of the symmetry-reduced semidefinite program.

\subsection{Related work}

For inversion, our companion paper~\cite[Theorem~1.1]{GASYMO2026inversion} gives the exact minima $d^2+1$ and $d^2+d-1$ for $d\geq3$.
Thus resetting the memory leaves the leading cost of inversion unchanged.
The approximate inversion bound of Chen, Yu and Zhang~\cite[Theorem~3.7]{CYZ2025approximation} implies $\Fopt_{n,d}\leq[n(d-1)+1]/d^2$ for transposition.
Indeed, a transposition circuit supplied with $\overline U$ inverts $U$ with the same average fidelity, since conjugation preserves Haar measure.
Each query to $\overline U$ costs $d-1$ calls to $U$ up to phase~\cite{MSM2019conjugation}.

In parallel, fixed fidelity $0<f<1$ costs $\Theta_f(d^2)$ queries.
Reporting an arbitrary output on failure of the probabilistic protocol gives fidelity at least $n/(n+d^2-1)$.
Conversely, the optimum equals that of unitary estimation~\cite[Theorem~3]{QE2022deterministic} and hence of deterministic port-based teleportation with $n+1$ ports~\cite[Theorem~1]{YKSQM2026correspondence}.
Each port contributes at most $1/d^2$.
Replacing the sender's measurement effect by the identity can only increase the contribution, and then the port is independent of the maximally mixed reference.

% !TEX root = ../main.tex
\section{From sequential circuits to probability flows}\label{short:cuts}

\subsection{Sequential circuits and fidelity}

\begin{figure}[ht]
\centering
\input{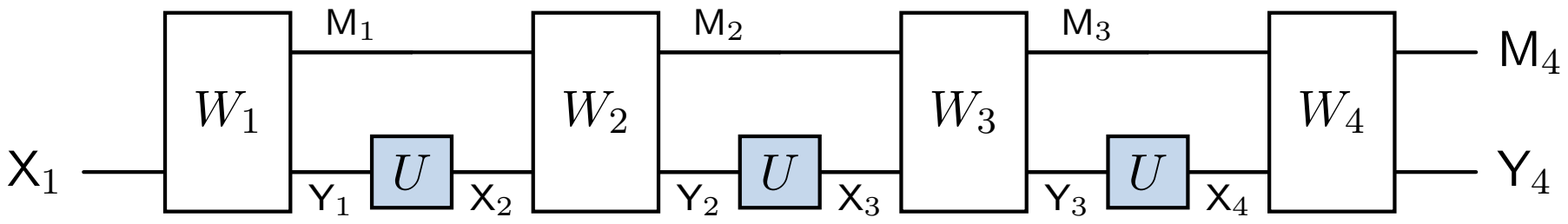}
\caption{A sequential circuit with three queries to $U$.
Query $i$ maps $\reg Y_i$ to $\reg X_{i+1}$ and leaves $\reg M_i$ unchanged.}
\label{short:queryfig}
\end{figure}

Fix $d\geq2$, $n\geq0$ and $N\coloneqq n+1$.
An $n$-query circuit $W$ alternates known isometries $W_i\colon\mathcal X_i\otimes\mathcal M_{i-1}\to\mathcal Y_i\otimes\mathcal M_i$ with queries $U\colon\mathcal Y_i\to\mathcal X_{i+1}$ (\cref{short:queryfig}),
\begin{equation}\label{short:model}
 W(U)\coloneqq W_N(U\otimes I)W_{N-1}\cdots W_2(U\otimes I)W_1 .
\end{equation}
Here $\mathcal X_i=\mathcal Y_i=\CC^d$ and $\mathcal M_0=\CC$.
For $n=0$ we take $W(U)=W_1$.
Keeping all environments in memory allows measurements and classical feedforward~\cite{CDP2009framework}.

With transposes in the computational basis and normalized Haar measure we write
\begin{equation}\label{short:fidelity}
 f_U(W)\coloneqq\big\|(\bra{\Phi_U}\otimes I)(I\otimes W(U))\ket\Phi\big\|^2,\qquad
 f(W)\coloneqq\int_{\U(d)} f_U(W)\,\mathrm dU,\qquad
 \Fopt_{n,d}\coloneqq\sup_W f(W).
\end{equation}
By continuity $f(W)=1$ precisely when $f_U(W)=1$ for every $U$.
In this case the pure target factors out of the joint state, so exactness is equivalent to
\begin{equation}\label{short:exact}
 W(U)\ket\psi=U^{\mathsf T}\ket\psi\otimes\ket{e_U}
 \qquad\text{for all $U$ and $\ket\psi$, with $\|\ket{e_U}\|=1$.}
\end{equation}
A \emph{clean} circuit has $\ket{e_U}=\mathrm e^{\mathrm i\theta(U)}\ket0$, with all memory registers reset.

\subsection{Left and right Bratteli diagrams}

\Cref{short:notation} recalls the representation theory we use.
Let $V=\CC^d$ be the defining representation of $\U(d)$ and $\W_\alpha$ the irreducible module of highest weight $\alpha$.
As in~\cite[Figs.~5 and~6]{GYMO2025sequential}, let $\widehat{\mathcal A}_{p,q}^d$ be the set of highest weights in $V^{\otimes p}\otimes\overline V^{\otimes q}$.
These weights label the irreducible modules of the commutant $\mathcal A_{p,q}^d$.

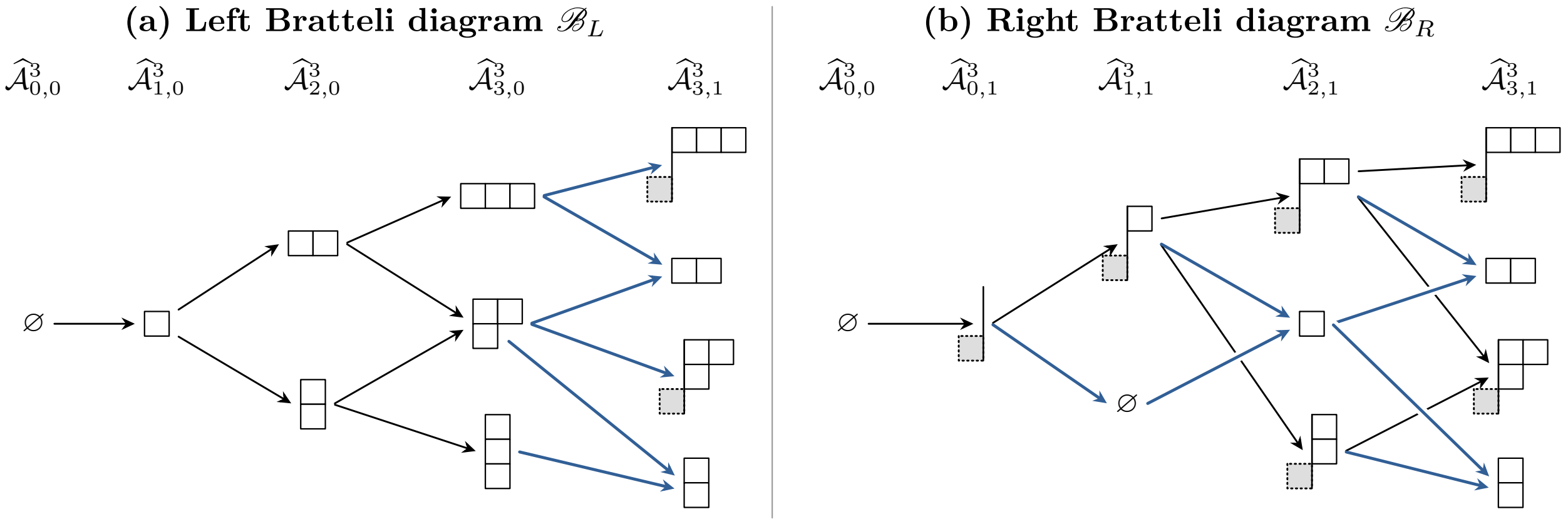
\begin{figure}[ht]
\centering
% !TEX root = ../main.tex
% The two chains of GYMO, Figs. 5 and 6, for n=d=3.
\begin{tikzpicture}[inv figure,x=1cm,y=1cm,
    heading/.style={font=\small\bfseries,inner sep=1pt},
    vertex/.style={inner sep=2pt},
    edge/.style={inv arrow,shorten <=.5pt,shorten >=.5pt},
    flow/.style={edge,draw=invAccent,line width=.9pt},
    bridge/.style={preaction={draw=white,line width=3pt,-}}]
  \newcommand{\shapevertex}[3]{%
    \node[vertex] (#1) at (#2) {\tikz[x=.26cm,y=.26cm]{\InvDiagram{#3}}};}
  % A staircase has three rows, including any zero rows.
  \newcommand{\stairvertex}[3]{%
    \node[vertex] (#1) at (#2) {\tikz[x=.26cm,y=.26cm]{
      #3
      \draw[inv cell,fill=black!13,densely dotted,line width=.55pt]
        (-1,-2) rectangle (0,-3);
      \draw[line width=.48pt] (0,0) -- (0,-3);
    }};%
    \coordinate (#1-in) at ([xshift=.26cm]#1.west);
    \coordinate (#1-out) at ([yshift=.26cm]#1.east);}
  \newcommand{\lastlevel}[1]{%
    \stairvertex{#1sthree}{7,1.68}{\InvDiagram{3}}
    \shapevertex{#1two}{7,.56}{2}
    \stairvertex{#1shook}{7,-.56}{\InvDiagram{2,1}}
    \shapevertex{#1eleven}{7,-1.68}{1,1}}
  \draw[invGrid,line width=.4pt] (7.80,3.35) -- (7.80,-2.05);
  \begin{scope}
    \node[heading] at (3.5,3.18) {(a) Left Bratteli diagram $\mathscr B_L$};
    \foreach \x/\p/\q in {0/0/0,1.30/1/0,2.95/2/0,4.90/3/0,7/3/1}
      \node at (\x,2.59) {$\widehat{\mathcal A}^{3}_{\p,\q}$};
    \node[vertex] (Lroot) at (0,0) {$\varnothing$};
    \shapevertex{Lone}{1.30,0}{1}
    \shapevertex{Lrow}{2.95,.85}{2}
    \shapevertex{Lcol}{2.95,-.85}{1,1}
    \shapevertex{Lthree}{4.90,1.35}{3}
    \shapevertex{Lhook}{4.90,0}{2,1}
    \shapevertex{Lcolumn}{4.90,-1.35}{1,1,1}
    \lastlevel{L}
    \draw[edge] (Lroot) -- (Lone);
    \draw[edge] (Lone) -- (Lrow.west);
    \draw[edge] (Lone) -- (Lcol.west);
    \draw[edge] (Lrow.east) -- (Lthree.west);
    \draw[edge] (Lrow.east) -- ([yshift=.055cm]Lhook.west);
    \draw[edge] (Lcol.east) -- ([yshift=-.055cm]Lhook.west);
    \draw[edge] (Lcol.east) -- (Lcolumn.west);
    \draw[flow] (Lthree.east) -- (Lsthree-in);
    \draw[flow] (Lthree.east) -- ([yshift=.055cm]Ltwo.west);
    \draw[flow] (Lhook.east) -- ([yshift=-.055cm]Ltwo.west);
    \draw[flow] (Lhook.east) -- (Lshook-in);
    \draw[flow] ([xshift=.105cm,yshift=.17cm]Lhook.south) -- ([yshift=.065cm]Leleven.west);
    \draw[flow] (Lcolumn.east) -- ([yshift=-.065cm]Leleven.west);
  \end{scope}
  \begin{scope}[xshift=8.60cm]
    \node[heading] at (3.5,3.18) {(b) Right Bratteli diagram $\mathscr B_R$};
    \foreach \x/\p/\q in {0/0/0,1.30/0/1,2.95/1/1,4.90/2/1,7/3/1}
      \node at (\x,2.59) {$\widehat{\mathcal A}^{3}_{\p,\q}$};
    \node[vertex] (Rroot) at (0,0) {$\varnothing$};
    \stairvertex{Rdual}{1.30,0}{}
    \stairvertex{Rsone}{2.95,.85}{\InvDiagram{1}}
    \node[vertex] (Rempty) at (2.95,-.85) {$\varnothing$};
    \stairvertex{Rstwo}{4.90,1.35}{\InvDiagram{2}}
    \shapevertex{Rone}{4.90,0}{1}
    \stairvertex{Rseleven}{4.90,-1.35}{\InvDiagram{1,1}}
    \lastlevel{R}
    \draw[edge] (Rroot) -- ([xshift=.26cm]Rdual.west);
    \draw[edge] (Rdual.east) -- (Rsone-in);
    \draw[edge] (Rsone-out) -- (Rstwo-in);
    \draw[edge] (Rsone.east) -- (Rseleven-in);
    \draw[edge] (Rstwo-out) -- (Rsthree-in);
    \draw[edge] (Rstwo.east) -- ([yshift=.13cm]Rshook-in);
    \draw[edge] (Rseleven.east) -- (Rshook-in);
    \draw[flow] (Rdual.east) -- (Rempty.west);
    \draw[flow,bridge] (Rempty.east) -- ([yshift=-.055cm]Rone.west);
    \draw[flow] (Rsone.east) -- ([yshift=.055cm]Rone.west);
    \draw[flow,bridge] (Rone.east) -- ([yshift=-.05cm]Rtwo.west);
    \draw[flow,bridge] (Rone.east) -- ([yshift=.055cm]Releven.west);
    \draw[flow] (Rstwo.east) -- ([yshift=.05cm]Rtwo.west);
    \draw[flow] (Rseleven.east) -- ([yshift=-.055cm]Releven.west);
  \end{scope}
\end{tikzpicture}%
\caption{Bratteli diagrams for $n=d=3$.
The blue arrows carry the probabilities~\eqref{short:gram:probability} obtained from the reduced SDP~\eqref{short:gram:blocks}.
Read them forward in $\mathscr B_R$ for $\mathcal E_0,\mathcal E_1,\mathcal E_2$ and backward in $\mathscr B_L$ for $\mathcal E_3$.}
\label{short:fig:bratteli}
\end{figure}

Level $i$ of each \emph{Bratteli diagram} in \cref{short:fig:bratteli} lists the highest weights after $i$ tensor factors.
The left diagram $\mathscr B_L$ adds $\overline V$ after the $n$ copies of $V$ and the right diagram $\mathscr B_R$ adds it first.
Both start at $\varnothing$ and end at $\BL{n+1}=\BR{n+1}=\widehat{\mathcal A}_{n,1}^d$.
Let $\Y_k=\{\gamma:\gamma\vdash_d k\}$ consist of Young diagrams with at most $d$ rows, padded with zeros, and put $\Y_{-1}=\emptyset$.
Write $\nu^-\coloneqq\nu-\e_d$, where $\e_r$ is the $r$th coordinate vector.
For $0\leq k\leq n$ the Pieri rules give
\begin{equation}\label{short:cuts:vertices}
 \BL{k}=\widehat{\mathcal A}_{k,0}^d=\Y_k,\qquad
 \BR{k+1}=\widehat{\mathcal A}_{k,1}^d=\Y_{k-1}\sqcup\{\nu^-:\nu\in\Y_k,\ \nu_d=0\}.
\end{equation}
The bipartitions $(\gamma,\varnothing)$ and $(\nu,\square)$ in~\cite{GYMO2025sequential} give the \emph{ordinary} vertex $\gamma$ and the \emph{signed} vertex $\nu^-$, where $\square=(1)$.
We draw $\nu^-$ as a \emph{staircase} with $\nu$ on the right and a dotted cell $(d,0)$ on the left.

Write $\alpha\to\gamma$ if $\gamma=\alpha+\e_r$ for some $r$, equivalently if $\W_\gamma$ occurs in $\W_\alpha\otimes V$.
Tensoring with $\overline V$ reverses this relation.
After $k$ queries we pair vertices of the two diagrams along the \emph{flow edges}
\begin{equation}\label{short:cuts:edges}
 \mathcal E_k\coloneqq\{(\alpha,\gamma)\in\BR{k+1}\times\BL{k}:\alpha\to\gamma\},
 \qquad \mathcal E_0=\{(\varnothing^-,\varnothing)\}.
\end{equation}
For $k<n$ these are the arrows of $\mathscr B_R$ from level $k+1$ to ordinary vertices at level $k+2$.
For $k=n$ they reverse the final arrows of $\mathscr B_L$.
On $\alpha\to\gamma$ we mark the cell $b=\gamma/\alpha=(r,c)$ of \emph{content} $c_b\coloneqq c-r$.
A \emph{signed edge} $\gamma^-\to\gamma$ cancels the dotted cell of content $-d$.
All other flow edges are ordinary.

Write $\rho_\alpha$ for the action on $\W_\alpha$ and $s(\alpha)\coloneqq\dim\W_\alpha$.
For $\beta=\alpha+\e_r$ the forward weight satisfies, by Weyl's dimension formula~\cite{FH1991representation},
\begin{equation}\label{short:cuts:weyl}
 w^+_{\alpha\to\beta}\coloneqq\frac{s(\beta)}{d\,s(\alpha)}
 =\frac1d\prod_{j\ne r}\left(1+\frac1{\alpha_r-\alpha_j+j-r}\right)
 \leq\frac1d\prod_{j>r}\left(1+\frac1{j-r}\right)=\frac{d+1-r}{d}.
\end{equation}
By Pieri's rule the weights sum to one over the children of an ordinary parent.
A signed parent has only one ordinary child, of weight at most $1/d$.

\subsection{The symmetry-reduced Gram SDP}\label{short:reduced}

As in our companion paper on inversion~\cite[Section~3]{GASYMO2026inversion}, we form the Gram matrix of each prefix's polynomial coefficients and average over $U\mapsto AUB^\dagger$.
\Cref{short:gram} derives the semidefinite program (SDP) in \cref{short:gram:reduced}.
Write $\to_L$ and $\to_R$ for the arrows of $\mathscr B_L$ and $\mathscr B_R$, respectively.

Level $i$ describes gate $W_i$ after $i-1$ queries.
Each pair $\alpha\in\BR{i}$ and $\beta\in\BL{i}$ labels a Gram block $G_i^{\alpha\beta}$.
For $i=N$ its indices are the common children in $\mathcal C_\alpha\cap\mathcal C_\beta$, where $\mathcal C_\alpha\coloneqq\{\gamma\in\BL{n}:\alpha\to\gamma\}$.
For $i\leq n$ they are the ordinary intermediate vertices on the paths
\begin{equation}\label{short:cuts:paths}
 \alpha\to\gamma\to\beta,\qquad
 \gamma\in\mathcal P_{\alpha\beta}\coloneqq\{\gamma\in\BR{i+1}:\alpha\to\gamma\to\beta\}.
\end{equation}

On the full path space, exchanging two copies of $V$ acts by Young's orthogonal form $S^{\alpha\beta}$~\cite{OV1996symmetric}.
For two cells in the same row or column there is only one path, with $S^{\alpha\beta}=(1)$ or $(-1)$, respectively.
We call this a \emph{scalar step}.
Otherwise we have a \emph{crossing} (\cref{short:fig:crossing}).
Ordering the two paths by the contents $c_1<c_2$ of their first cells gives
\begin{equation}\label{short:cuts:swap}
 S^{\alpha\beta}=\Sw_{\Delta},\qquad \Delta\coloneqq c_2-c_1\geq2,\qquad
 \Sw_r\coloneqq\begin{pmatrix}
  1/r & \sqrt{1-1/r^2}\\[2pt]
  \sqrt{1-1/r^2} & -1/r
 \end{pmatrix}.
\end{equation}

For transposition we exchange $V$ with $\overline V$.
To get from $\gamma$ to $\lambda$, we can add a cell via $\beta$ and then remove one, or remove a cell via $\alpha$ and then add one.
Reversing the two dual edges by~\eqref{short:cuts:cg} gives the coefficients
\begin{equation}\label{short:gram:mixed}
 \widehat S^{\alpha\beta}_{\lambda\gamma}
 \coloneqq\frac{\eta_{\alpha\gamma}}{\eta_{\lambda\beta}}S^{\alpha\beta}_{\lambda\gamma},
 \qquad
 \eta_{\alpha\gamma}\coloneqq(-1)^{r-1}\sqrt{\frac{s(\alpha)}{s(\gamma)}}
 \quad(\gamma=\alpha+\e_r).
\end{equation}
Here $\widehat S^{\alpha\beta}$ has one column for each ordinary $\gamma\in\mathcal P_{\alpha\beta}$ and one row for every $\lambda\in\mathcal P_{\alpha\beta}$, including signed vertices.

Write $G_1$ for the unique first block.

\Needspace{12\baselineskip}
\begin{theorem}[Symmetry-reduced Gram SDP]\label{short:gram:reduced}
Fix $d\geq2$, $n\geq0$ and $N=n+1$.
Let $G=(G_i^{\alpha\beta})$ be a family of real symmetric blocks indexed by $\{\gamma\in\BL{i-1}:\alpha\to\gamma,\ \gamma\to_L\beta\}$, omitting empty blocks.
With $\widehat S^{\alpha\beta}$ as in~\eqref{short:gram:mixed}, the optimal fidelity is
\begin{equation}\label{short:gram:blocks}
\boxed{\begin{aligned}
 \Fopt_{n,d}&=\max_G\ \frac{1}{d^2}\sum_{\alpha\in\BR{N}}
 \sum_{\gamma,\gamma'\in\mathcal C_\alpha}G_N^{\alpha\alpha}[\gamma,\gamma']\\
 \textnormal{s.t.}\;
 &G_1=[1],\qquad G_i^{\alpha\beta}\succeq0
 &&(1\leq i\leq N,\ \alpha\in\BR{i},\ \beta\in\BL{i}),\\
 &\sum_{\mu:\,\beta\to_L\mu}G_i^{\lambda\mu}[\beta,\beta]
 =\sum_{\alpha:\,\alpha\to_R\lambda}
 \bigl(\widehat S^{\alpha\beta}G_{i-1}^{\alpha\beta}(\widehat S^{\alpha\beta})^{\mathsf T}\bigr)[\lambda,\lambda]
 &&(2\leq i\leq N,\ (\lambda,\beta)\in\mathcal E_{i-1}).
\end{aligned}}
\end{equation}
Each $n$-query circuit $W$ gives a feasible family with objective value $f(W)$.
Conversely, each feasible family with objective value $f$ gives an $n$-query circuit $W$ with $f_U(W)=f$ for every $U\in\U(d)$.
\end{theorem}

This SDP is remarkably similar to the one in our companion paper on unitary inversion~\cite[Eq.~(3.17)]{GASYMO2026inversion}.
The objectives have the same form, and both SDPs impose one balance equation per edge.
Here the sum on the left runs over the children of $\beta$ for $i<N$ and its parents for $i=N$.

\subsection{Probability flows and optimal fidelity}\label{short:flows}

For $1\leq i\leq N$, a feasible family $G$ assigns to each edge after $i-1$ queries the probability
\begin{equation}\label{short:gram:probability}
 p_{\alpha\gamma}\coloneqq\frac{\eta_{\alpha\gamma}^2}{d}
 \sum_{\mu:\,\gamma\to_L\mu}G_i^{\alpha\mu}[\gamma,\gamma]
 \qquad ((\alpha,\gamma)\in\mathcal E_{i-1}).
\end{equation}
Rescaling the Gram vectors by $\eta_{\alpha\gamma}/\sqrt d$ cancels the dual factors in~\eqref{short:gram:mixed}.

\begin{definition}[Probability flow]\label{short:flow:def}
A \emph{flow} $(p,h)\in\mathcal F_{n,d}$ assigns weights $p_{\alpha\gamma}\geq0$ to the edges in $\mathcal E_0,\ldots,\mathcal E_n$, with $p_{\varnothing^-,\varnothing}=1$.
For $1\leq i\leq n$ each nonempty block $(\alpha,\beta)$ has input and output amplitudes
\begin{equation}\label{short:cuts:crossing}
 h^{\alpha\beta}\in\CC^{\mathcal P_{\alpha\beta}},\qquad
 h^{\alpha\beta}_\gamma=0\quad(\gamma_d=-1),\qquad
 \widetilde h^{\alpha\beta}=S^{\alpha\beta}h^{\alpha\beta}.
\end{equation}
The edge weights satisfy
\begin{align}
 p_{\alpha\gamma}
 &=\sum_{\beta\in\BL{i}:\,\gamma\to\beta}|h^{\alpha\beta}_\gamma|^2
 &&\text{for all }(\alpha,\gamma)\in\mathcal E_{i-1},\label{short:cuts:input}\\
 p_{\lambda\beta}
 &=\sum_{\alpha\in\BR{i}:\,\alpha\to\lambda}|\widetilde h^{\alpha\beta}_\lambda|^2
 &&\text{for all }(\lambda,\beta)\in\mathcal E_i.\label{short:cuts:output}
\end{align}
\end{definition}

In the inversion flow~\cite[Definition~3.4 and proof of Theorem~3.5]{GASYMO2026inversion}, $h_\lambda$ describes the diagonal block $G_i^{\lambda\lambda}$.
For $\lambda\ne\mu$, the scalar block $G_i^{\lambda\mu}$ transports probability $t(e,e')$ from $e$ to $e'$ while preserving the marked cell.
Here every query block has order at most two, so we use $h^{\alpha\beta}$ even for scalar blocks and need no separate $t$.

Summing~\eqref{short:cuts:input} and~\eqref{short:cuts:output} and using orthogonality of $S^{\alpha\beta}$ gives $\sum_{(\alpha,\gamma)\in\mathcal E_k}p_{\alpha\gamma}=1$ at every level.

\begin{figure}[ht]
\centering
% !TEX root = ../main.tex
\begin{tikzpicture}[inv figure,x=1cm,y=1cm,
    flow vertex/.style={inner sep=2pt},
    flow weight/.style={fill=white,inner sep=1.5pt},
    flow arrow/.style={inv arrow,line width=.70pt}]
  \newcommand{\flowvertex}[4]{%
    \node[flow vertex] (#1) at (#2) {\tikz[x=.43cm,y=.43cm]{\InvDiagram{#3}#4}};}
  \newcommand{\lowercell}{\InvCell{inv marked}{2}{1}{\scriptsize $-1$}}
  \newcommand{\uppercell}{\InvCell{inv secondary}{1}{2}{\scriptsize $1$}}
  \flowvertex{start}{-4.9,0}{1}{}
  \flowvertex{first}{0,.92}{1,1}{\lowercell}
  \flowvertex{second}{0,-.92}{2}{\uppercell}
  \flowvertex{endpt}{4.9,0}{2,1}{\lowercell\uppercell}
  % Each label is the contribution of this block to the edge probability.
  \foreach \vertex/\j in {first/1,second/2}{
    \draw[flow arrow] (start) -- node[midway,flow weight] {$|h_{\gamma_{\j}}|^2$} (\vertex);
    \draw[flow arrow] (\vertex) -- node[midway,flow weight] {$|\widetilde h_{\gamma_{\j}}|^2$} (endpt);}
  \node[left=3pt of start] {$\alpha$};
  \node[right=3pt of endpt] {$\beta$};
  \node[left=3pt of first,yshift=5.5pt] {$\gamma_1$};
  \node[left=3pt of second,yshift=-5.5pt] {$\gamma_2$};
  \node at (0,0) {$\widetilde h=\Sw_2 h$};
\end{tikzpicture}%
\caption{A crossing from $\alpha=(1)$ to $\beta=(2,1)$ with $\Delta=1-(-1)=2$.
The arrows show this block's contributions to the edge probabilities in~\eqref{short:cuts:input} and~\eqref{short:cuts:output}.}
\label{short:fig:crossing}
\end{figure}
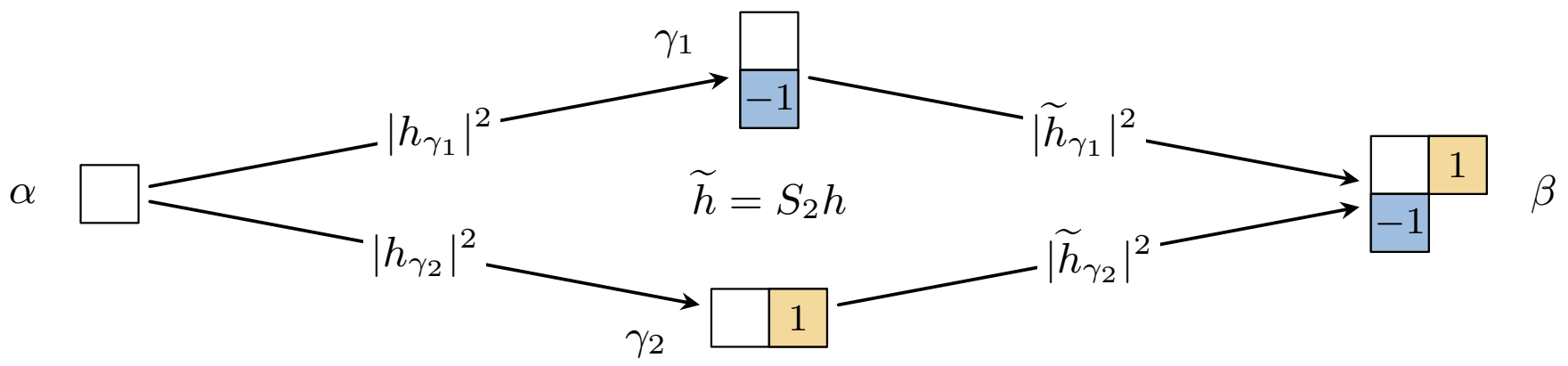

\begin{example}[The first query and a crossing]\label{short:example:first}
The first query has $\alpha=\varnothing^-$, $\beta=\square$ and $\Delta=d$.
In the row order $\varnothing,\square^-$ the only column of $\widehat S^{\varnothing^-,\square}$ is $((-1)^{d-1},1)^{\mathsf T}$.
After rescaling, the first column of $\Sw_d$ gives $p_{\varnothing,\square}=1/d^2$ and $p_{\square^-,\square}=1-1/d^2$.
From a signed parent the first cell has content $-d$.
If the next has content $c$, a fraction $(d+c)^{-2}$ reaches the ordinary edge and the rest stays signed.

Both inputs are available in \cref{short:fig:crossing}.
Up to scale, take $h=(\sqrt3/2,\pm1/2)^{\mathsf T}$.
The plus sign gives $S_2h=h$, while the minus sign sends all the mass to the second output, $S_2h=(0,1)^{\mathsf T}$.
\end{example}

At the last gate the amplitudes on all edges leaving a common parent can add coherently.

\begin{theorem}[Optimal fidelity from a flow]\label{short:cuts:flow}
For $d\geq2$, $n\geq0$ and $N=n+1$,
\begin{equation}\label{short:cuts:fidelity}
 \boxed{\displaystyle \Fopt_{n,d}=\max_{(p,h)\in\mathcal F_{n,d}}\sum_{\alpha\in\BR{N}}
 \left(\sum_{\beta\in\mathcal C_\alpha}\sqrt{w^+_{\alpha\to\beta}p_{\alpha\beta}}\right)^2 .}
\end{equation}
Each flow gives a circuit attaining its score for every $U$.
A flow is \emph{perfect}, i.e., has score one, if and only if there is a probability distribution $q$ on $\BR{n+1}$ such that
\begin{equation}\label{short:gram:perfect}
 p_{\alpha\beta}=q_\alpha w^+_{\alpha\to\beta}\quad((\alpha,\beta)\in\mathcal E_n),\qquad
 q_\alpha=0\quad(\alpha_d=-1).
\end{equation}
A clean exact circuit exists if and only if $n=wd+1$ for an integer $w\geq0$ and a perfect flow has $q_{(w^d)}=1$.
\end{theorem}

For $n=0$, $G_1=[1]$ gives $\Fopt_{0,d}=1/d^2$.
For $n=1$ the parents in \cref{short:example:first} have dimensions $1$ and $d^2-1$, giving $\Fopt_{1,d}=d^{-2}+(1-d^{-2})/(d^2-1)=2/d^2$ as in~\cite[Eq.~(55)]{QE2022deterministic}.

% !TEX root = ../main.tex
\begin{proof}[Proof of \cref{short:cuts:flow}]
For $i\leq n$ write $G_i^{\alpha\beta}=xx^{\mathsf T}+yy^{\mathsf T}$ with $x,y$ real and put $z=x+\mathrm i y$.
Set $h_\gamma^{\alpha\beta}=\eta_{\alpha\gamma}z_\gamma/\sqrt d$ on ordinary paths and zero on signed paths.
By~\eqref{short:gram:mixed},
\begin{equation}\label{short:gram:amplitudes}
 \widetilde h_\lambda^{\alpha\beta}
 =\sum_{\gamma\in\mathcal P_{\alpha\beta}}S_{\lambda\gamma}^{\alpha\beta}h_\gamma^{\alpha\beta}
 =\frac{\eta_{\lambda\beta}}{\sqrt d}\bigl(\widehat S^{\alpha\beta}z\bigr)_\lambda .
\end{equation}
Since $\eta_{\varnothing^-,\varnothing}^2=d$,~\eqref{short:gram:probability} gives $p_{\varnothing^-,\varnothing}=1$.
For $i\leq n$ it gives~\eqref{short:cuts:input}.
Multiplying the level $i+1$ constraint in~\eqref{short:gram:blocks} by $\eta_{\lambda\beta}^2/d$ gives~\eqref{short:cuts:output}.
Conversely, $z_\gamma=\sqrt d\,h_\gamma^{\alpha\beta}/\eta_{\alpha\gamma}$ on ordinary paths gives $G_i^{\alpha\beta}=\operatorname{Re}(zz^\dagger)$ for $i\leq n$.
We can therefore mix flows by taking convex combinations of their Gram matrices.

For fixed final probabilities let $g_\gamma$ be Gram vectors of $G_N^{\alpha\alpha}$.
By~\eqref{short:gram:probability}, $\|g_\gamma\|^2\leq d\,p_{\alpha\gamma}/\eta_{\alpha\gamma}^2=d^2w^+_{\alpha\to\gamma}p_{\alpha\gamma}$, so
\begin{equation}\label{short:gram:final}
 \frac1{d^2}\sum_{\gamma,\gamma'\in\mathcal C_\alpha}G_N^{\alpha\alpha}[\gamma,\gamma']
 =\frac1{d^2}\left\|\sum_{\gamma\in\mathcal C_\alpha}g_\gamma\right\|^2
 \leq\left(\sum_{\gamma\in\mathcal C_\alpha}\sqrt{w^+_{\alpha\to\gamma}p_{\alpha\gamma}}\right)^2 .
\end{equation}
Taking $g_\gamma=d\sqrt{w^+_{\alpha\to\gamma}p_{\alpha\gamma}}$ and $G_N^{\alpha\beta}=0$ for $\alpha\ne\beta$ satisfies the final constraint and attains equality for every $\alpha$.
This proves~\eqref{short:cuts:fidelity}, including pointwise attainment.

Put $q_\alpha=\sum_{\gamma\in\mathcal C_\alpha}p_{\alpha\gamma}$.
By Cauchy--Schwarz the right-hand side of~\eqref{short:gram:final} is at most $q_\alpha\sum_{\gamma\in\mathcal C_\alpha}w^+_{\alpha\to\gamma}$.
The weights sum to one for ordinary parents and at most $1/d$ for signed parents.
Since $\sum_\alpha q_\alpha=1$, equality in the total score holds exactly under~\eqref{short:gram:perfect}.
The clean condition follows from the form of the final memory state proved in \cref{short:gram:clean}.
\end{proof}

For exact transposition, imposing~\eqref{short:gram:perfect} on the last query outputs eliminates the final blocks, leaving only blocks of order at most two.
For a clean circuit we also impose $n=wd+1$ and $q_{(w^d)}=1$.

% !TEX root = ../main.tex
\Needspace{8\baselineskip}
\section{Upper bound: explicit protocol}\label{short:upper}

We solve the Gram SDP~\eqref{short:gram:blocks} with objective value one by constructing a perfect flow $(p,h)$ as in \cref{short:flow:def,short:cuts:flow}.
For a single ordinary terminal parent $\tau$, condition~\eqref{short:gram:perfect} reads
\begin{equation}\label{short:upper:terminal}
 n=|\tau|+1,\qquad q_\tau=1,\qquad
 p_{\tau\beta}=w^+_{\tau\to\beta}\quad(\beta\in\mathcal C_\tau).
\end{equation}
We work backward from these probabilities, removing one column at a time.
The clean protocol starts from a rectangle $(w^d)$.
With unrestricted memory we append a smaller rectangle that lets us halve the leading term in $w$.

For an ordinary parent we specify the outputs $\widetilde h^{\alpha\beta}$ at query $k$ and recover the inputs by $h^{\alpha\beta}=S^{\alpha\beta}\widetilde h^{\alpha\beta}$, since $(S^{\alpha\beta})^2=I$.
We specify signed blocks forward from the root.
We impose $p_{\varnothing^-,\varnothing}=1$, match~\eqref{short:cuts:input} and~\eqref{short:cuts:output} at intermediate levels and use~\eqref{short:upper:terminal} at level $n$.
If two parts of the construction use the same block, we add their matrices $\operatorname{Re}(hh^\dagger)$.
The sum has order at most two, so we can write it as $xx^{\mathsf T}+yy^{\mathsf T}$.
As $S^{\alpha\beta}$ is real, $h=x+\mathrm i y$ gives the summed probabilities on both sides.
Unspecified amplitudes are zero.

By~\eqref{short:gram:amplitudes} and~\eqref{short:gram:final}, the corresponding SDP solution on ordinary indices is
\begin{equation}\label{short:upper:solution}
 G_k^{\alpha\beta}[\gamma,\gamma']
 =\frac{d\,\operatorname{Re}(h^{\alpha\beta}_\gamma\overline{h^{\alpha\beta}_{\gamma'}})}
 {\eta_{\alpha\gamma}\eta_{\alpha\gamma'}}\quad(1\leq k\leq n),\qquad
 G_N^{\tau\tau}[\gamma,\gamma']=d^2 w^+_{\tau\to\gamma}w^+_{\tau\to\gamma'}.
\end{equation}
All other final blocks vanish.
The objective is $(\sum_{\gamma\in\mathcal C_\tau}w^+_{\tau\to\gamma})^2=1$, so \cref{short:gram:reduced} gives an exact sequential circuit.

\subsection{Column removal}\label{short:upper:period}

For $Q\geq1$ and $0\leq i<d$, define the edge at \emph{site $i$ of column $Q$} by
\[
 \beta_{Q,i}=\bigl(Q^{d-i},(Q-1)^i\bigr),\qquad
 E_{Q,i}=(\beta_{Q,i}-\e_{d-i},\beta_{Q,i}).
\]
The mark is the bottom cell of column $Q$, at level $Qd-i$.
A distribution $a$ on the sites records the mass passed between successive parts of the construction.
Other steps can use the same edge, so $a_i$ can be smaller than $p_{E_{Q,i}}$.

To find the target distribution in column one, run the first steps forward from the root.
Let $C_j=(1^j)$, with $C_0=\varnothing$, and set $m_0=1$.
At query $j=1,\ldots,d$ use only the ordinary input of block $(C_{j-1}^-,C_j)$ and set
\[
 h^{C_{j-1}^-,C_j}_{C_{j-1}}=\sqrt{m_{j-1}},\qquad
 m_j=m_{j-1}\left(1-\frac1{(d-j+1)^2}\right).
\]
By \cref{short:example:first}, the mass $m_{j-1}-m_j$ goes to $E_{1,d-j}$ and $m_j$ stays signed.
The last step is scalar and $m_d=0$.
With $a_{\geq r}=\sum_{i\geq r}a_i$ denoting a tail, the resulting distribution $b$ satisfies
\begin{equation}\label{short:upper:law}
 b_i=\frac1{(i+1)^2}\prod_{\ell=i+2}^d(1-1/\ell^2)
 =\frac{d+1}{d(i+1)(i+2)},\qquad b_{\geq r}=\frac{d-r}{d(r+1)} .
\end{equation}

Backward scalar steps let us pass from $a$ to $c$ whenever $a\preceq c$, meaning $a_{\geq r}\leq c_{\geq r}$ for every $r$.
Send $f_i=c_{\geq i+1}-a_{\geq i+1}$ from site $i$ to $i+1$ by the same-column step $\widetilde h=\sqrt{f_i}$, $h=-\sqrt{f_i}$.
With $f_{-1}=f_{d-1}=0$ these contributions balance since
\begin{equation}\label{short:upper:balance}
 a_i+f_{i-1}=c_i+f_i\qquad(0\leq i<d).
\end{equation}

\begin{figure}[ht]
\centering
% !TEX root = ../main.tex
% The marked cuts in a period and the two addable cells of the terminal parent.
\begin{tikzpicture}[inv figure,x=1cm,y=1cm,
    heading/.style={font=\small\bfseries,inner sep=1pt}]
  \node[heading] at (1.90,1.77) {(a) One period for $d=3$};
  \node[heading] at (10.02,1.77) {(b) The parent $((w+k)^H,w^{d-H})$};
  \draw[invGrid,line width=.45pt] (6.00,1.87) -- (6.00,-2.31);
  \foreach \j in {0,...,3}
    \node at (1.55*\j,1.17) {$j=\j$};
  \foreach \i in {0,...,2}{
    \node[anchor=east] at (-.6,.47-1.11*\i) {$i=\i$};
    \foreach \j in {0,...,3}{
      \begin{scope}[shift={(1.55*\j,.47-1.11*\i)},x=.29cm,y=.29cm]
        \pgfmathtruncatemacro{\gap}{abs(\i-\j)}
        \ifnum\gap=2
          \ifnum\j<3
            \draw[invAccent,line width=.75pt,rounded corners=2pt]
              (-1.42,-1.84) rectangle (1.42,1.84);
          \fi
        \fi
        \pgfmathtruncatemacro{\leftheight}{3-min(\i,\j)}
        \pgfmathtruncatemacro{\rightheight}{3-max(\i,\j)}
        \pgfmathtruncatemacro{\markcol}{ifthenelse(\i<\j,-1,0)}
        \begin{scope}[shift={({ifthenelse(\rightheight==0,.5,0)},\leftheight/2)}]
          \foreach \r in {1,...,\leftheight}
            \draw[inv cell] (-1,-\r) rectangle ++(1,1);
          \ifnum\rightheight>0
            \foreach \r in {1,...,\rightheight}
              \draw[inv cell] (0,-\r) rectangle ++(1,1);
          \fi
          \draw[inv marked] (\markcol,\i-2) rectangle ++(1,-1);
          \fill (\markcol+.5,\i-2.5) circle (1.10pt);
        \end{scope}
      \end{scope}
    }
  }
  \begin{scope}[shift={(8.14,.67)},x=.32cm,y=.32cm]
    \InvDiagram{7,7,7,7,7,3,3,3,3}
    \foreach \c in {4,...,7}
      \foreach \r in {1,...,5}
        \draw[inv marked] (\c-1,1-\r) rectangle ++(1,-1);
    \foreach \c/\r in {8/1,4/6}{
      \draw[inv open,fill=invContrast] (\c-1,1-\r) rectangle ++(1,-1);
      \fill (\c-.5,.5-\r) circle (1.10pt);}
    \node[anchor=west] at (8.88,-.5) {row $1$};
    \node[anchor=west] at (4.35,-5.5) {row $H+1$};
    \draw[decorate,decoration={brace,amplitude=3pt},thin] (-.35,-9)--(-.35,0) node[midway,left=3pt] {$d$};
    \draw[decorate,decoration={brace,amplitude=3pt},thin] (0,.35)--(3,.35) node[midway,above=3pt] {$w$};
    \draw[decorate,decoration={brace,amplitude=3pt},thin] (3.15,.35)--(7,.35) node[midway,above=3pt] {$k$};
    \draw[decorate,decoration={brace,amplitude=3pt},thin] (8.35,0)--(8.35,-5) node[midway,right=3pt] {$H$};
  \end{scope}
\end{tikzpicture}%
\caption{(a) The edges $E_Q(i,j)$ with the first $Q-2$ columns omitted.
The outlined edges $E_Q(0,2)$ and $E_Q(2,0)$ form the two outputs of a crossing with $\Delta=3$.
(b) The terminal parent for unrestricted memory.
We append the blue rectangle of height $H$ and width $k$.
The dashed cells are the two possible marks.}
\label{short:upper:columns}
\end{figure}
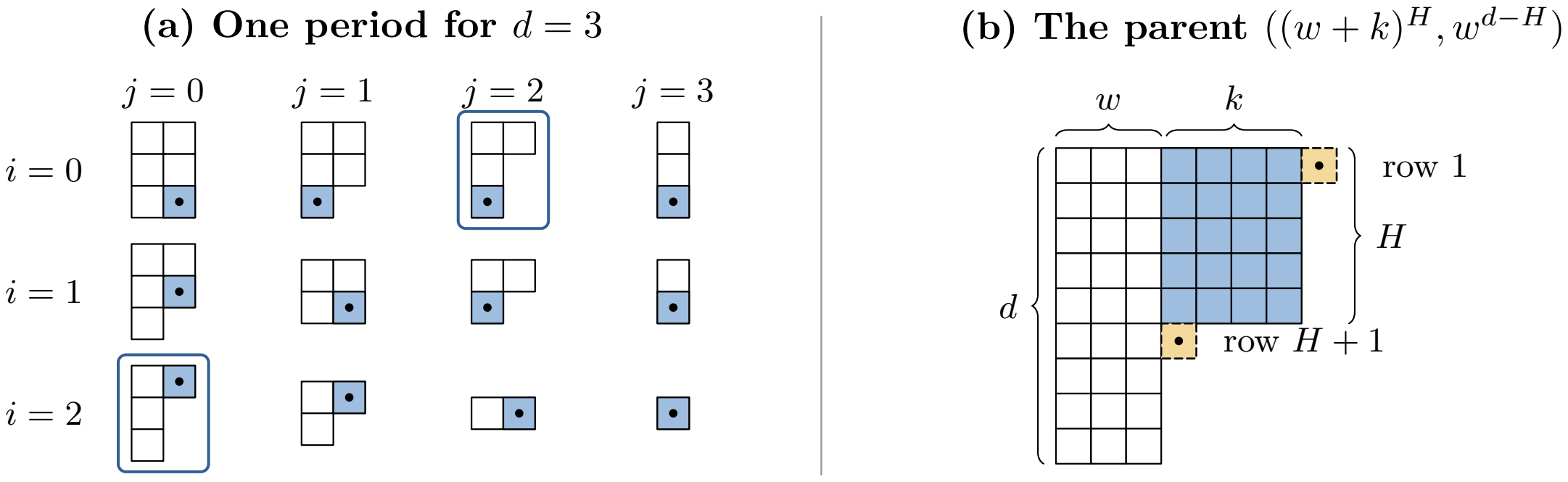

To decrease the tails we use crossings between columns $Q$ and $Q-1$.
A \emph{period} removes column $Q\geq2$ by following the grid in \cref{short:upper:columns}(a).
For $0\leq i<d$ and $0\leq j\leq d$, the child of $E_Q(i,j)$ has $Q-2$ full columns followed by heights $d-i,d-j$ in decreasing order, omitting zeros.
Mark the bottom cell of the column of height $d-i$, taking the right column at a tie.
Thus $E_Q(i,0)=E_{Q,i}$ and $E_Q(i,d)=E_{Q-1,i}$.
Since $E_Q(i,j)$ lies at level $Qd-i-j$, a path from site $i$ to site $r$ in one period takes $d+r-i$ steps.
Entries above level $n$ have zero amplitude since every backward step lowers the level by one.

Start with $u_i=\sqrt{a_i}$ on $E_Q(i,0)$ and process $0\leq i\leq j<d$ in lexicographic order, keeping the signs of the amplitudes.
\begin{itemize}[leftmargin=*,nosep]
\item For $i=j$ the same-row step $\widetilde h=h=u_i$ takes $E_Q(i,i)$ to $E_Q(i,i+1)$.
\item For $i<j$ the edges $E_Q(i,j)$ and $E_Q(j,i)$ mark the two corners of a common child $\beta$.
Delete both corners to obtain $\alpha$, giving a block at query $Qd-i-j$.
In the content order of~\eqref{short:cuts:swap}, the output edges are $E_Q(j,i),E_Q(i,j)$ and the input edges are $E_Q(i,j+1),E_Q(j,i+1)$.
Set $\widetilde h^{\alpha\beta}=(u_j,u_i)^{\mathsf T}$ and replace $(u_i,u_j)^{\mathsf T}$ by
\begin{equation}\label{short:upper:rotation}
 h^{\alpha\beta}=\Sw_\Delta\binom{u_j}{u_i}
 =R_\Delta\binom{u_i}{u_j},\qquad
 R_\Delta=\begin{pmatrix}
  \sqrt{1-1/\Delta^2} & 1/\Delta\\[2pt]
  -1/\Delta & \sqrt{1-1/\Delta^2}
 \end{pmatrix},\qquad \Delta=j-i+1 .
\end{equation}
\end{itemize}
Along each row $i$ we visit $E_Q(i,0),\ldots,E_Q(i,d)$ in order, so the two assignments at each interior edge agree.
The period returns $a'_i=u_i^2$ on column $Q-1$.
Only probabilities must match between periods, so we can choose fresh phases.

\begin{example}[A clean qubit circuit]
For $d=2$ two periods from $\tau=(2^2)$ give
\[
 \binom01 \ \xrightarrow{R_2}\ \binom{1/2}{\sqrt3/2}
 \ \xrightarrow{R_2}\ \binom{\sqrt3/2}{1/2}=\sqrt b .
\]
Thus two periods give a clean five-query circuit, optimal since at least four queries are needed and $2w+1$ is odd.
\end{example}

For general $d$, the product of the rotations involving site zero has first row $\sqrt b$.
Thus site zero collects the squared overlap of $\sqrt a$ with $\sqrt b$.
A similar projection describes every tail.

\begin{lemma}[One period]\label{short:upper:prefix}
Starting with amplitudes $\sqrt{a_j}$, a period returns a distribution $a'$ with
\begin{equation}\label{short:upper:prefixeq}
 a'_{\geq r+1}=a_{\geq r}-\frac1{b_{\geq r}}
 \left(\sum_{j\geq r}\sqrt{a_j b_j}\right)^2
 \qquad(0\leq r<d).
\end{equation}
\end{lemma}

In other words, the output tail starting at $r+1$ retains precisely the squared norm of the component of $(\sqrt{a_j})_{j\geq r}$ orthogonal to $(\sqrt{b_j})_{j\geq r}$.
We prove this by induction on $d$ in \cref{short:proofs:prefix}.

\subsection{Perfect flows}\label{short:upper:preparation}

Suppose the distribution $a$ in column $w+1$ satisfies $a_{\geq r}\leq A b_{\geq r}$ for every $r$, where $1\leq A\leq d^2$.
We give a rule that reaches $b$ in about $\tfrac14\ln A$ periods.
The clean protocol starts at the last site and needs $A=d^2$.
Spreading the mark over several rows reduces $A$ to $d^{1+o(1)}$.

To see why the logarithm appears, place the sites at
\begin{equation}\label{short:upper:grid}
 x_r=-\ln b_{\geq r}=\ln\frac{d(r+1)}{d-r},\qquad
 x_0=0,\qquad x_{d-1}=2\ln d,\qquad x_d=\infty .
\end{equation}
If $x$ has density $e^{-x}$ on $x\geq0$, then $b_i$ is the probability that $x\in[x_i,x_{i+1})$.
Conditioned on $x\geq x_r$, the variable $z=x-x_r$ has the same exponential law for every $r$.
This lets us move all the tails at once by translating a single density $\rho$ across the grid.
For a shift $s$ we prescribe the distribution
\begin{equation}\label{short:upper:sites}
 a_i(s)=\frac{1}{Z_s}\int_{x_i}^{x_{i+1}}\rho(x-s)\,\mathrm dx,\qquad
 Z_s=\int_{-s}^\infty\rho(x)\,\mathrm dx .
\end{equation}

The overlap in~\eqref{short:upper:prefixeq} is with the conditional exponential distribution beyond $x_r$.
For $y=x_r-s$ the corresponding continuous overlap, before division by $\sqrt{Z_s}$, satisfies
\begin{equation}\label{short:upper:overlap}
 C(y)=\int_0^\infty e^{-z/2}\sqrt{\rho(y+z)}\,\mathrm dz,\qquad
 \sqrt{\rho(y)}=\tfrac12 C(y)-C'(y).
\end{equation}
The second identity follows by changing variables to $y+z$ and differentiating.
Where $\rho$ varies slowly, $C(y)^2\approx4\rho(y)$ since $\int_0^\infty e^{-z/2}\,\mathrm dz=2$.
Shifting the density to the left by $v$ removes about $v\rho(y)$ from the unnormalized tail at $y$.
Thus on a fine grid one period should suffice for a shift of nearly four units.

We choose the overlap $C$ first and recover $\rho$ from~\eqref{short:upper:overlap}.
For the initial shift $\ln A$ to dominate the given tails, it suffices that $\rho$ vanish on $(-\infty,0)$ and $e^x\rho(x)$ be nondecreasing.
To end at $b$ exactly, we require $e^x\rho(x)$ to be constant for all sufficiently large $x$.
We meet both conditions by taking $C=g^4$ and joining two exponentials in $g$ by a cosine with matching values and derivatives.
Put $\Lambda=\ln d$, $\epsilon=(4+\Lambda^{2/3})^{-1}$, $\theta=\arctan(1/\sqrt\epsilon)$ and $D=16\theta/\sqrt\epsilon$.
Define
\begin{equation}\label{short:upper:profile}
 g(x)=\begin{cases}
 e^{x/8},&x<0,\\
 \cos(\theta-\sqrt\epsilon\,x/8)/\cos\theta,&0\leq x\leq D,\\
 e^{(D-x)/8},&x>D,
 \end{cases}
 \qquad
 \rho(x)=\tfrac14 g(x)^6\bigl(g(x)-8g'(x)\bigr)^2 .
\end{equation}
Here $8g'/g$ decreases from $1$ to $-1$, so $C/2-C'\geq0$ and integration gives~\eqref{short:upper:overlap}.
The two exponential pieces give $\rho(x)=0$ for $x\leq0$ and $\rho(x)=e^{D-x}$ for $x\geq D$.

For $0\leq r<d-1$, \eqref{short:upper:prefixeq} compares sites $r$ and $r+1$, so shifting by $v$ requires covering $v+\Delta_r$, where $\Delta_r=x_{r+1}-x_r$.
Starting at $s_0=\ln A$, set
\begin{equation}\label{short:upper:shift}
 L=\frac{4}{(1+5\epsilon/4)^2},\qquad
 s_{\ell+1}=s_\ell-v(s_\ell),\qquad
 v(s)=L-\max_{\substack{0\leq r<d-1\\-6<x_r-s<D}}\Delta_r ,
\end{equation}
taking the empty maximum to be zero.
Since $\Delta_r\leq\ln4<L$, there is a first index $w=w_d(A)$ with $s_w\leq-D$.

Start in column $w+1$ and use scalar steps to pass from $a$ to $a(s_0)$.
For $\ell=0,\ldots,w-1$, apply one period to $a(s_\ell)$ in column $w+1-\ell$, then use scalar steps in column $w-\ell$ to reach $a(s_{\ell+1})$.
The last distribution is $a(s_w)=b$ by the exponential tail of $\rho$.
We check all the scalar steps in \cref{short:upper:speed}.

For the clean protocol take $w=w_d(d^2)$ and $\tau=(w^d)$.
The unique child gives $E_{w+1,d-1}$, so $a_{d-1}=1=d^2b_{d-1}$.
By \cref{short:cuts:flow} the $wd+1$ queries suffice.

With unrestricted memory we can reduce $A$ by spreading the mark over the top $H$ rows.
We use the clean construction in dimension $H$ because in its first-column distribution $b^{(H)}$ the top $u$ rows carry at most $u/H$ of the mass by~\eqref{short:upper:law}.
For $d=2,3$ use the clean protocol, and for $d\geq4$ set
\begin{equation}\label{short:upper:dimensions}
 H=\lceil d/\Lambda\rceil,\qquad k=w_H(H^2),\qquad
 A=\min\{d^2,d^2(k+1)/H\},\qquad w=w_d(A).
\end{equation}
Append the $k$ columns of the clean construction in dimension $H$ to $(w^d)$.
This gives $\tau=((w+k)^H,w^{d-H})$ and $n=wd+kH+1$.
The two children of $\tau$ are shown in \cref{short:upper:columns}(b).
By~\eqref{short:cuts:weyl}, the mark in row $H+1$ has probability
\[
 \omega=w^+_{\tau\to\tau+\e_{H+1}}
 =\frac{d-H}{d}\prod_{j=1}^H\frac{k+j-1}{k+j}
 =\frac{d-H}{d}\frac{k}{H+k}.
\]
We treat the two marks separately.
\begin{itemize}[leftmargin=*,nosep]
\item From the mark in row $1$, use the clean protocol in dimension $H$ backward, stopping at its first-column distribution $b^{(H)}$ before the signed steps.
Add $(w^d)$ to every diagram and multiply the amplitudes by $\sqrt{1-\omega}$.
This shifts the contents by $w$ and preserves every $\Delta$.
\item From the mark in row $H+1$, start with mass $\omega$.
For each edge $(\lambda,\beta)$ of mass $m$ with $|\beta|>wd+1$, delete the lowest removable cell of $\lambda$ outside $(w^d)$ to obtain $\alpha$.
Set $\widetilde h^{\alpha\beta}_\lambda=\sqrt m$ and the other output, if present, to zero.
Use $h^{\alpha\beta}=S^{\alpha\beta}\widetilde h^{\alpha\beta}$ and continue with the resulting squared amplitudes.
Every predecessor still contains $(w^d)$, so after $kH$ steps the only possible edge is $E_{w+1,d-1}$.
\end{itemize}
By~\eqref{short:upper:law}, the mass the two branches pass to the first $u$ rows of column $w+1$ is
\begin{equation}\label{short:upper:prepared}
 a_{\geq d-u}=(1-\omega)b^{(H)}_{\geq H-\min(u,H)}+\omega
 \leq\frac{u+k}{H}\qquad(1\leq u\leq d).
\end{equation}
Indeed, $b^{(H)}_{\geq H-u}=u/[H(H-u+1)]$ for $u\leq H$ and $\omega\leq k/H$.
Since $b_{\geq d-u}\geq u/d^2$, the ratio is at most $\min\{d^2,d^2(k+1)/H\}=A$.
We finish with $w_d(A)$ periods.
Each path has length $n$ since every backward step lowers the level by one.

\subsection{Query complexity}\label{short:upper:speed}

To join successive periods by~\eqref{short:upper:balance}, we need the following tail bounds.

\begin{lemma}[Translation by one period]\label{short:upper:move}
If $a_{\geq r}\leq A b_{\geq r}$ for every $r$, then $a\preceq a(\ln A)$.
A period starting from $a(s)$ returns $a'\preceq a(s-v(s))$.
\end{lemma}

To see what limits the shift, fix $0\leq r<d-1$ and put $y=x_r-s$.
By Cauchy--Schwarz on each grid interval, the squared overlap subtracted in~\eqref{short:upper:prefixeq} is at least $C(y)^2/Z_s$.
Since the new tail starts at $x_{r+1}$, it suffices that the mass of $\rho$ between $y$ and $y+v(s)+\Delta_r$ be at most $C(y)^2=g(y)^8$.
For $y\leq-6$ this interval has zero mass, and for $y\geq D$ the entire tail has mass $g(y)^8$.
For $-6<y<D$ our choice of $v(s)$ limits the interval length to $L$.

\begin{lemma}[Mass in an interval of length $L$]\label{short:upper:window}
For every $y\in\RR$, $\int_y^{y+L}\rho(x)\,\mathrm dx\leq g(y)^8$.
\end{lemma}

We prove both lemmas in \cref{short:proofs:translation}.
By \cref{short:upper:move} all scalar steps are feasible, completing the solution~\eqref{short:upper:solution} for both protocols.

It remains to count periods.
The profile must travel a distance $\ln A+D+O(1)$.
Only near the endpoints of the grid do gaps exceed $\epsilon$, so all but $O(D+\ln(1/\epsilon))$ periods shift the profile by $4-O(\epsilon)$.
Balancing the loss $O(\epsilon\Lambda)$ against the width $D=O(\epsilon^{-1/2})$ explains our choice $\epsilon\asymp\Lambda^{-2/3}$.
In \cref{short:proofs:width} we show that uniformly for $1\leq A\leq d^2$,
\begin{equation}\label{short:upper:width}
 w_d(A)=\tfrac14\ln A+O(\Lambda^{1/3}).
\end{equation}

\begin{theorem}[Query complexity of the two protocols]\label{short:upper:theorem}
With $A,H,k$ as in~\eqref{short:upper:dimensions}, the query counts in \cref{short:upper:preparation} satisfy
\begin{equation}\label{short:upper:counts}
 \begin{aligned}
 d\,w_d(A)+kH+1 &=\tfrac14 d\ln d+O\bigl(d(\ln d)^{1/3}\bigr) &&\text{(unrestricted)},\\
 d\,w_d(d^2)+1 &=\tfrac12 d\ln d+O\bigl(d(\ln d)^{1/3}\bigr) &&\text{(clean)} .
 \end{aligned}
\end{equation}
\end{theorem}
\begin{proof}
Taking $A=d^2$ in~\eqref{short:upper:width} gives the clean bound.
For the unrestricted protocol $k=w_H(H^2)=O(\ln H)$, so the extra rectangle costs $kH=O(d)$ queries.
By~\eqref{short:upper:dimensions}, $\ln A=\Lambda+O(\ln\Lambda)$.
Substituting in~\eqref{short:upper:width} gives the unrestricted bound.
\end{proof}

% !TEX root = ../main.tex
\Needspace{8\baselineskip}
\section{Lower bound for arbitrary sequential circuits}\label{short:lower}

The protocols in \cref{short:upper} remove one column at a time.
We show that growing several columns at once cannot improve the leading query cost.
A \emph{potential} is a function $P\colon\bigcup_{t=0}^n\mathcal E_t\to\RR$ on the flow edges~\eqref{short:cuts:edges}, with $P_{\alpha\gamma}\coloneqq P(\alpha,\gamma)$.
We seek a positive $P$, independent of the flow $(p,h)$, satisfying
\begin{equation}\label{short:lower:mean}
 \mathbb E_t[P]\coloneqq\sum_{(\alpha,\gamma)\in\mathcal E_t}p_{\alpha\gamma}P_{\alpha\gamma},
 \qquad \mathbb E_{t+1}[P]\leq\mathbb E_t[P]\quad(0\leq t<n).
\end{equation}
For a clean exact flow the final edge is fixed, so its potential cannot exceed $P_{\varnothing^-,\varnothing}$.
For unrestricted memory, if~\eqref{short:lower:mean} holds for every flow, then~\eqref{short:cuts:fidelity} gives
\begin{equation}\label{short:lower:criterion}
\begin{aligned}
 \Fopt_{n,d}
 &\overset{\mathrm{(i)}}{\leq}
 \max_{(p,h)\in\mathcal F_{n,d}}\sum_{\alpha\in\BR{n+1}}
 \left(\sum_{\beta\in\mathcal C_\alpha}\frac{w^+_{\alpha\to\beta}}{P_{\alpha\beta}}\right)
 \left(\sum_{\beta\in\mathcal C_\alpha}p_{\alpha\beta}P_{\alpha\beta}\right)\\
 &\overset{\mathrm{(ii)}}{\leq}
 P_{\varnothing^-,\varnothing}\max_{\alpha\in\BR{n+1}}
 \sum_{\beta\in\mathcal C_\alpha}\frac{w^+_{\alpha\to\beta}}{P_{\alpha\beta}} .
\end{aligned}
\end{equation}
In (i) we split each summand as $\sqrt{w^+_{\alpha\to\beta}/P_{\alpha\beta}}\sqrt{p_{\alpha\beta}P_{\alpha\beta}}$ and apply Cauchy--Schwarz.
In (ii) we maximize the first factor and sum the second to get $\mathbb E_n[P]\leq\mathbb E_0[P]$.
Thus we seek a potential that is small at the root and large on terminal edges of large weight.

\subsection{The crossing inequality}

By \cref{short:flow:def} it suffices to check~\eqref{short:lower:mean} block by block.
For a parent $\alpha$ put $c_i=\#\{r:\alpha_r\leq i\}$ for $i\geq-1$.
A mark in column $i+1$ has label $i$, row $d+1-c_i$ and content $c_i+i-d$.
This includes the signed mark with $i=-1$ and $c_{-1}=1$.
Adding the cell to the parent decreases $c_i$ by one and leaves all other counts unchanged.
For fixed $\alpha$ the label $i$ determines $\gamma$, so we write $P_i=P_{\alpha\gamma}$.

Fix a crossing $(\alpha,\beta)$ with intermediate vertices $\gamma_1,\gamma_2$ as in \cref{short:fig:crossing}.
Let $\gamma_1/\alpha$ and $\gamma_2/\alpha$ have labels $i<j$, respectively, so $\Delta=c_j-c_i+j-i$.
We use a prime for the output potential of the same mark.
For ordinary $\alpha$ we have
\[
 P_i=P_{\alpha\gamma_1},\qquad P_j=P_{\alpha\gamma_2},\qquad
 P'_i\coloneqq P_{\gamma_2\beta},\qquad P'_j\coloneqq P_{\gamma_1\beta}.
\]
The output marked $i$ has parent $\gamma_2$, so its count $c_j$ decreases by one while the other counts stay fixed.
Similarly, for mark $j$ only $c_i$ decreases.
The path order in~\eqref{short:cuts:swap} therefore lists the output marks as $j,i$.
Since $\widetilde h=\Sw_\Delta h$, monotonicity for all $h$ is equivalent to
\begin{equation}\label{short:lower:matrix}
 \diag(P_i,P_j)\succeq \Sw_{\Delta}\diag(P'_j,P'_i)\Sw_{\Delta}^{\mathsf T}.
\end{equation}
If $\alpha$ is signed, then $\gamma_2$ is signed, so $(\alpha,\gamma_2)$ is absent and the second input vanishes by~\eqref{short:cuts:crossing}.
We may then choose the auxiliary entry $P_j$ freely.
We will have $P'_i\leq P_i$ and $P'_j\leq P_j$, giving a nonnegative trace for the matrix difference.
Expanding its determinant leaves the condition
\begin{equation}\label{short:lower:discrete}
 (P_j-P_i)(P'_j-P'_i)\leq\Delta^2(P_i-P'_i)(P_j-P'_j).
\end{equation}
For equal drops $u$, this reads $u\geq |P_j-P_i|/\Delta$.
Thus the amplitude $1/\Delta$ sets the scale of the drop required at a crossing.

To motivate the potential, treat $m$ counts as independent positive real variables and put $x_s=\ln c_s$.
We model $P_i$ by $e^{\tau F_i(x)}$ with $\tau>0$ and $F_i$ smooth.
Write $\partial_j F_i(x)\coloneqq\partial F_i(x)/\partial x_j$, holding all other coordinates fixed.
For mark $i$ the step $c_j\mapsto c_j-1$ suggests the linear approximation
\[
 P_i-P'_i\ \approx\ \frac{\partial}{\partial c_j}e^{\tau F_i(x)}
 =\frac{\tau e^{\tau F_i(x)}}{c_j}\,\partial_j F_i(x).
\]
In~\eqref{short:lower:discrete} we approximate both drops this way and replace $P'_j-P'_i$ by $P_j-P_i$ and $\Delta$ by $c_j-c_i$.
Taking square roots and dividing by $\tau e^{\tau(F_i+F_j)/2}$ gives the candidate inequality
\[
 \sigma_\tau(|F_j-F_i|)\leq
 \frac{c_j-c_i}{\sqrt{c_ic_j}}\sqrt{\partial_j F_i\,\partial_i F_j}
 =\sigma(x_j-x_i)\sqrt{\partial_j F_i\,\partial_i F_j},
\]
where $\sigma(z)=2\sinh(z/2)$ and $\sigma_\tau(z)=\sigma(\tau z)/\tau$.
In \cref{short:lower:finite} we use the following lemma to prove the discrete inequality without these approximations.

\Needspace{10\baselineskip}
\begin{lemma}[Differential inequality in logarithmic coordinates]\label{short:analytic}
Let $\Lambda=\ln d$, $0<T\leq2\Lambda$, $\rho=\Lambda^{-3}$ and $m\geq2$.
For $0<\tau\leq\tau_0$ with $\tau_0$ fixed, there is a permutation-equivariant, coordinatewise nondecreasing $C^1$ map $F:[0,T]^m\to\RR^m$ such that
\begin{align}
 a x_i-B-2(m-1)-\rho\ \leq\ &F_i(x)\ \leq x_i+2(m-1)+\rho,\label{short:lower:range}\\
 \sigma_\tau(|F_j-F_i|)\ \leq\ &\sigma(|x_j-x_i|)
 \left(\sqrt{\partial_j F_i\,\partial_i F_j}+O(\rho)\right).\label{short:lower:cone}
\end{align}
The map is $a$-Lipschitz in the maximum norm, and its first derivatives are $O(1/\rho)$-Lipschitz in each coordinate.
We may take $a=1/(1+\tau)$ and $B=0$.
For sufficiently small $\tau$ we may also take $a=1$ and $B=O(\tau^2 T)$.
For fixed $\tau_0$ all constants are uniform in $m,T,\tau$ in the stated ranges for large $d$.
\end{lemma}

To see where the constant two in~\eqref{short:lower:range} comes from, consider two coordinates at distance $z>0$ in the limit $\tau\to0$.
Moving each towards the other by $f(z)$ gives equality in the limiting inequality when $z-2f(z)=\sigma(z)f'(z)$.
The solution with $f(0)=0$ tends to two as $z\to\infty$ and has $f'(0)=1/3$.
If we add the shifts over all pairs, then at $x_1=\cdots=x_m$ we get $\partial_i F_i=1-(m-1)/3$.
This violates monotonicity for $m\geq5$.

Instead we associate to $x$ the curve $u(s)=s-2\sum_i\tanh((s-x_i)/4)$.
Each coordinate contributes a step from $2$ to $-2$.
Where several steps overlap, the curve can decrease.
In \cref{short:walker} we let a random walk follow the increasing branches and jump across the decreasing ones.
Averaging over the walk gives a monotone map in which the other $m-1$ coordinates together displace each $x_i$ by at most $2(m-1)$.
In \cref{short:appendix:window} we smooth this map and change coordinates to obtain \cref{short:analytic} for $\tau>0$.

\Needspace{7\baselineskip}
\subsection{The discrete potential}\label{short:lower:finite}

A count can drop to zero, and there can be as many as $n$ columns.
We regularize the logarithm and retain a separate coordinate only for columns that can be nearly full.
Set $L=\Lambda^8$, $C=d/\Lambda$ and $H=d/\Lambda^3$.
Assume $n\leq d\Lambda$ and take $d$ sufficiently large that $H>L$.
For $0\leq k\leq d$ define $\ell(k)$, the dimension $m$ and the correction $\zeta$ by
\begin{equation}\label{short:lower:coords}
 \ell(k)\coloneqq\ln\frac{(L+k)E(0)}{L E(k)},\qquad
 \begin{array}{c|ccc}
 &E(k)&m&\zeta\\ \hline
 \text{unrestricted}&H+k&\lfloor n/(d-C)\rfloor+2&2\ell'(C)\\
 \text{clean},\ n=wd+1&d+L-k&w+2&0
 \end{array} .
\end{equation}
Set $x_i=\ell(c_i)$ for $-1\leq i\leq m-2$ and let mark $i$ use coordinate $i^*=\min\{i,m-2\}$.
For unrestricted memory $c_{m-2}\geq C$, or else the first $m-1$ columns contain more than $n$ cells.
Later marks share this last coordinate.
Subtracting $\zeta$ per query compensates for the omitted coordinates.

In a clean exact flow every occupied child is contained in the terminal child $(w+1,w^{d-1})$.
Indeed, a block with positive input mass has a positive output by orthogonality, and the output child contains each input child.
Following positive edges to the last level proves the claim.
Thus every occupied column has its own coordinate.

Both changes of coordinates preserve the factor $\sigma$ in~\eqref{short:lower:cone}.
Since $E$ is affine, $\ell'(k)=(E(0)-LE')/((L+k)E(k))$, and substitution gives
\begin{equation}\label{short:mobius}
 (l-k)\sqrt{\ell'(k)\ell'(l)}=\sigma(\ell(l)-\ell(k)),\qquad
 0<\ell'\leq2/L,\qquad |(\ln\ell')'|\leq2/L .
\end{equation}
The interval length $T=\ell(d)$ is $\Lambda-O(\ln\Lambda)$ for unrestricted memory and $2\Lambda-O(\ln\Lambda)$ for a clean flow.
We add a small multiple of the sum of the coordinates so that decreasing any retained count gives a positive drop even when the corresponding derivative of $F_i$ vanishes.

\begin{lemma}[Monotonicity under a query]\label{short:lower:transfer}
Let $F$ be as in \cref{short:analytic} for $T=\ell(d)$ and $m$ from~\eqref{short:lower:coords}.
For $(\alpha,\gamma)\in\mathcal E_t$ with mark $i$, compute $x$ from $\alpha$, set $\eta=\Lambda^{-2}$ and define
\begin{equation}\label{short:lower:exponential}
 P_{\alpha\gamma}\coloneqq e^{\tau R_i},\qquad R_i\coloneqq F_{i^*}(x)+\eta\sum_{s=-1}^{m-2} x_s-\zeta t .
\end{equation}
For large $d$ this gives~\eqref{short:lower:mean} for all flows in the first case and all clean exact flows in the second.
\end{lemma}

The correction $\eta\sum_s x_s-\zeta t$ is the same for both marks at a crossing, so it cancels in $R_j-R_i$.
It increases the drops in both exponents enough to absorb the errors in~\eqref{short:lower:cone} and in replacing derivatives by finite differences.
We give the estimates in \cref{short:proofs:transfer}.

\subsection{Fidelity bounds}

The signed mark at the root has count one, so its coordinate is close to zero.
A clean exact flow ends at count $d$, with coordinate $T$.
The displacement $2(m-1)$ in~\eqref{short:lower:range} enters twice, once at each end of the flow.
The correction in~\eqref{short:lower:exponential} is bounded since $\eta mT=O(1)$ and $n\zeta=O(1)$.
Thus \cref{short:lower:transfer} gives
\[
 aT-B\leq 4(m-1)+O(1)=4n/d+O(1).
\]
We recover the four units per $d$ queries of \cref{short:upper} without assuming that columns grow one at a time.
Letting $\tau\downarrow0$ with $a=1/(1+\tau)$ and $B=0$ gives the leading constant $1/2$ because $T=2\Lambda-O(\ln\Lambda)$.

With unrestricted memory the terminal mark may have a small count $c_i$.
Its weight is then at most $c_i/d$ by~\eqref{short:cuts:weyl}.
This allows us to use the same endpoint comparison in the weighted sum in~\eqref{short:lower:criterion}, now with $T=\Lambda-O(\ln\Lambda)$.

\begin{theorem}[Lower bounds]\label{short:lower:theorem}
For $\Lambda=\ln d$ we have $\nmin(d)\geq\tfrac14 d\Lambda-O(d\ln\Lambda)$ and $\nclean(d)\geq\tfrac12 d\Lambda-O(d\ln\Lambda)$.
Uniformly for $0\leq n\leq d\Lambda$ and the choices of $a,B,\tau$ in \cref{short:analytic},
\begin{equation}\label{short:lower:strong}
 \Fopt_{n,d}\leq\exp\{\tau[4n/d-a\Lambda+B+O(\ln\Lambda)]\}.
\end{equation}
\end{theorem}

We prove \cref{short:lower:theorem} in \cref{short:proofs:fidelity}.
For approximate transposition we optimize~\eqref{short:lower:strong} over $\tau>0$.

\begin{proof}[Proof of \cref{short:main}]
First suppose $n\leq c\,d\Lambda$ for fixed $0<c<1/4$.
Using $a=1/(1+\tau)$ and $B=0$ in~\eqref{short:lower:strong} gives
\[
 \ln\Fopt_{n,d}\leq\left(4c\tau-\frac{\tau}{1+\tau}\right)\Lambda+O_\tau(\ln\Lambda).
\]
The coefficient is minimized at $\tau=1/(2\sqrt c)-1$, where it equals $-(1-2\sqrt c)^2$.

Near $d\Lambda/4$ we need the sharper choice $a=1$, $B=O(\tau^2T)$ from \cref{short:analytic}.
We claim that for absolute constants $A,b>0$,
\begin{equation}\label{short:window:tail}
 n\leq d(\Lambda/4-r\Lambda^{1/3}),\quad r\geq0
 \qquad\Longrightarrow\qquad \Fopt_{n,d}\leq A e^{-b r^{3/2}} .
\end{equation}
For $1\leq r\leq\Lambda^{2/3}/4$ the exponent in~\eqref{short:lower:strong} is at most $-4\tau r\Lambda^{1/3}+O(\tau^3\Lambda+\tau\ln\Lambda)$.
With $\tau=\epsilon\sqrt r\,\Lambda^{-1/3}$ the first term is $-4\epsilon r^{3/2}$ and the errors are $O(\epsilon^3r^{3/2})+o(\epsilon r^{3/2})$ uniformly in $r$.
Choose $\epsilon>0$ sufficiently small and increase $A$ to cover $r<1$ and bounded $d$.
Thus a fixed $f>0$ requires $n\geq d\Lambda/4-O_f(d\Lambda^{1/3})$.
Combining this with \cref{short:upper:theorem,short:lower:theorem} gives~\eqref{short:counts}.
\end{proof}

\Needspace{16\baselineskip}
% !TEX root = ../main.tex
\section*{Acknowledgements}
\addcontentsline{toc}{section}{Acknowledgements}

D.G.\ and M.O.\ were supported by the Dutch Research Council (NWO) through National Growth Fund grant NGF.1623.23.025, ``Qudits in theory and experiment''.
D.G.\ would like to thank the Isaac Newton Institute for Mathematical Sciences, Cambridge, for support and hospitality during the programme \emph{Mathematics of many-body entanglement}, where work on this paper was undertaken.
This work was supported by EPSRC grant EP/Z000580/1.

S.A.\ received support from MEXT Q-LEAP (\mbox{JPMXS0120319794}) and JST CREST (\mbox{JPMJCR2113}).
M.S.\ acknowledges support from the National Science Centre, Poland, under the SONATA BIS~14 grant No.~\mbox{UMO-2024/54/E/ST2/00316}.
S.Y.\ was supported by JSPS KAKENHI Grant No.~26K25550.
The work of S.Y.\ and M.M.\ was supported by MEXT Q-LEAP (\mbox{JPMXS0118069605}), JST CREST (\mbox{JPMJCR25I5}), JST ASPIRE (\mbox{JPMJAP25A3}), JST NEXUS (\mbox{JPMJNX26C9}), and IBM Quantum.

\paragraph*{Use of AI.}
Our approach builds on our work on unitary inversion.
We obtained our results on unitary transposition with the help of successive OpenAI models, from GPT-6 Astra through GPT-6.3 Astra.
We also used OpenAI and Anthropic models to write the manuscript and improve the exposition.

\Needspace{6\baselineskip}
\phantomsection
\addcontentsline{toc}{section}{\refname}
\bibliographystyle{unsrturl}
\begingroup
\footnotesize
\bibliography{references}
\endgroup

\Needspace{14\baselineskip}
\appendix
\addtocontents{toc}{\protect\setcounter{tocdepth}{1}}
\crefalias{section}{appendix}
\setlength{\abovedisplayskip}{6pt plus 2pt minus 2pt}
\setlength{\belowdisplayskip}{6pt plus 2pt minus 2pt}
% !TEX root = ../main.tex
\section{Notation and representation theory}\label{short:notation}

Register $\reg X$ has finite-dimensional Hilbert space $\mathcal X$.
We use the computational basis for conjugates and transposes, take Haar measure of total mass one and suppress permutations of labelled factors.
For a map $Z\colon\mathcal Y\to\mathcal X$ and a channel $\mathcal N$ with Kraus operators $K_e$ we use
\begin{equation}\label{short:rep:choi}
 \dket{Z}\coloneqq\sum_a\ket a\otimes Z\ket a,\qquad
 \dbraket{Z}{Z'}=\Tr(Z^\dagger Z'),\qquad
 \operatorname{Choi}(\mathcal N)=\sum_e\dproj{K_e}.
\end{equation}
In particular $\ket\Phi=\dket I/\sqrt d$ for the maximally entangled state of two copies of $V=\CC^d$.

\subsection{Young diagrams and highest weights}

A partition $\gamma\vdash_d k$ has weakly decreasing row lengths $\gamma_1,\ldots,\gamma_d\geq0$ summing to $k$.
Cell $b=(r,c)$ in row $r$ and column $c$ has content $c_b=c-r$.
For example, $(3^2,1)$ denotes $(3,3,1)$ and its last row has one cell of content $-2$.
A standard tableau of shape $\gamma$ is a path $\varnothing\to\cdots\to\gamma$ adding one cell at a time.
These tableaux form the set $\SYT(\gamma)$ indexing a basis of the irreducible $S_k$-module $\mathcal S_\gamma$, the Specht module.
The hook length $\hook_\gamma(b)$ counts $b$, the cells to its right in the same row and the cells below it in the same column.

An irreducible representation $\rho_\alpha\colon\U(d)\to\U(\W_\alpha)$ is indexed by a weakly decreasing integer vector $\alpha$.
Adding $(w^d)$ to $\alpha$ tensors $\rho_\alpha$ with $\det^w$.
In particular $\rho_\varnothing(U)=1$, $\rho_\square(U)=U$ and $\rho_{\varnothing^-}(U)=\overline U$ in the corresponding bases.
The hook length and Weyl dimension formulas give~\cite{FH1991representation}
\begin{equation}\label{short:rep:weyl}
 d_\gamma\coloneqq\dim\mathcal S_\gamma=|\SYT(\gamma)|=\frac{k!}{\prod_{b\in\gamma}\hook_\gamma(b)},\qquad
 s(\alpha)\coloneqq\dim\W_\alpha=\prod_{1\leq j<l\leq d}\frac{\alpha_j-\alpha_l+l-j}{l-j}.
\end{equation}
The Pieri rules describe the addition of a single wire,
\begin{equation}\label{short:rep:pieri}
 \W_\alpha\otimes V\cong\bigoplus_{\gamma:\,\alpha\to\gamma}\W_\gamma,\qquad
 \W_\gamma\otimes\overline V\cong\bigoplus_{\alpha:\,\alpha\to\gamma}\W_\alpha .
\end{equation}
Indeed, $\overline V\cong\det^{-1}\otimes\bigwedge^{d-1}V$, so the second rule adds a cell in $d-1$ distinct rows and subtracts one from every row.
For an ordinary $\gamma$ the only possible signed parent is $\gamma^-=\gamma-\e_d$ when $\gamma_d=0$.
This gives the common last level in \cref{short:fig:bratteli}.

\subsection{The Schur basis and the exchange of two wires}

Schur--Weyl duality decomposes the commuting actions of $\U(d)$ and $S_k$ as
\begin{equation}\label{short:rep:schur}
 V^{\otimes k}\cong\bigoplus_{\gamma\vdash_d k}\W_\gamma\otimes\mathcal S_\gamma,\qquad
 U^{\otimes k}\cong\bigoplus_{\gamma\vdash_d k}\rho_\gamma(U)\otimes I_{\mathcal S_\gamma}.
\end{equation}
In the Schur basis $\ket{\gamma,p,T}$, a wire permutation acts on the tableau $T$ and $U^{\otimes k}$ acts on $p$.
We choose the real change of basis of~\cite[Lemmas~A.1 and~A.2]{GASYMO2026inversion}.
For $\alpha\to\gamma$, the adjoint $C_\alpha^\gamma=(\CG_\alpha^\gamma)^\dagger$ of the Clebsch--Gordan block embeds the summand $\W_\gamma$ in~\eqref{short:rep:pieri}.
With $D_\gamma^\alpha=(\dCG_\gamma^\alpha)^\dagger$ for the dual embedding, our conventions are
\begin{equation}\label{short:cuts:cg}
 C_\alpha^\gamma\colon\W_\gamma\to\W_\alpha\otimes V,\qquad
 D_\gamma^\alpha\colon\W_\alpha\to\W_\gamma\otimes\overline V,\qquad
 (D_\gamma^\alpha)_{pr,a}=\eta_{\alpha\gamma}(C_\alpha^\gamma)_{ar,p}.
\end{equation}
Indeed, contracting $(C_\alpha^\gamma)^\dagger$ with the invariant vector $\sum_r\ket{r,r}$ gives an intertwiner from $\W_\alpha$ to $\W_\gamma\otimes\overline V$.
Its squared Hilbert--Schmidt norm is $s(\gamma)$, so Schur's lemma gives the factor $\sqrt{s(\alpha)/s(\gamma)}$.
For $\gamma=\alpha+\e_r$ we choose the Hodge sign in~\eqref{short:gram:mixed}, as in $\overline{\e_r}\mapsto(-1)^{r-1}\e_1\wedge\cdots\wedge\widehat{\e_r}\wedge\cdots\wedge\e_d$, where the hat denotes omission and we suppress the determinant factor.

The two paths in \cref{short:fig:crossing} correspond to the two standard tableaux of shape $(2,1)$.
Let $\tau$ exchange the last two copies of $V$.
For paths $\alpha\to\gamma\to\beta$ put $C_{\alpha\beta}^{\gamma}=(C_\alpha^\gamma\otimes I)C_\gamma^\beta$.
Young's orthogonal form~\cite{OV1996symmetric} gives
\begin{equation}\label{short:rep:swap}
 (I\otimes\tau)C_{\alpha\beta}^{\gamma}
 =\sum_{\lambda\in\mathcal P_{\alpha\beta}} S^{\alpha\beta}_{\lambda\gamma} C_{\alpha\beta}^{\lambda}.
\end{equation}
For successive cells $a,b$ the diagonal coefficient is $1/(c_b-c_a)$ and the coefficient of the reversed order is the nonnegative square root of $1-(c_b-c_a)^{-2}$.
This gives~\eqref{short:cuts:swap} and the signs of the scalar steps.
For signed vertices, shifting the whole path by $(1^d)$ makes its weights ordinary, preserves the embeddings up to the common determinant factor and adds one to both contents.

% !TEX root = ../main.tex
\section{Derivation of the symmetry-reduced Gram SDP}\label{short:gram}

The Gram semidefinite program (SDP) has the same constraints as for inversion~\cite[Theorem~3.1]{GASYMO2026inversion}.
The target enters only through the objective.
We prove \cref{short:gram:reduced} and the clean condition in \cref{short:cuts:flow}.

\subsection{One Gram matrix per circuit prefix}
For a matrix $Z\colon\mathcal Y\to\mathcal X$ between copies of $\CC^d$, use the convention~\eqref{short:rep:choi} and put $\mathcal Q_t\coloneqq\Sym^t(\mathcal Y\otimes\mathcal X)$.
Replacing each query in~\eqref{short:model} by $Z$ gives the prefixes
\[
 \Psi_0(Z)\coloneqq W_1,\qquad \Psi_t(Z)\coloneqq W_{t+1}(Z\otimes I)\Psi_{t-1}(Z)\quad(1\leq t\leq n),\qquad \Psi_n(U)=W(U).
\]
Homogeneity of degree $t$ gives a unique \emph{coefficient operator} $\widehat\Psi_t\colon\mathcal X_1\otimes\mathcal Q_t\otimes\mathcal Y_{t+1}\to\mathcal M_{t+1}$ satisfying
\begin{equation}\label{short:gram:coeff}
 \widehat\Psi_t\bigl(\ket\psi\otimes\dket Z^{\otimes t}\otimes\ket y\bigr)
 =(\bra y\otimes I)\Psi_t(Z)\ket\psi
 \qquad\text{for each basis vector $\ket y$.}
\end{equation}
Set $X_t\coloneqq\widehat\Psi_t^\dagger \widehat\Psi_t$ and let $J_t$ include $\mathcal X_1\otimes\mathcal Q_t$ into $\mathcal X_1\otimes\mathcal Q_{t-1}\otimes\mathcal Y_t\otimes\mathcal X_{t+1}$ by separating the last query.
Since $\bra b U^{\mathsf T}\ket a=U_{ab}$, the vector in~\eqref{short:fidelity} is $\widehat\Psi_n\ket{\omega_n(U)}/d$, where
\begin{equation}\label{short:gram:payoff}
 \ket{\omega_n(U)}\coloneqq\sum_{a,b}\overline{U_{ab}}\ket a\otimes\dket U^{\otimes n}\otimes\ket b,
 \qquad \Omega_n\coloneqq\frac1{d^2}\int_{\U(d)}\proj{\omega_n(U)}\,\mathrm dU .
\end{equation}
\begin{theorem}[Gram SDP for transposition]\label{short:gram:thm}
For $d\geq2$ and $n\geq0$ the optimal fidelity is
\begin{equation}\label{short:gram:program}
 \boxed{\begin{aligned}
 \Fopt_{n,d}=\max_X\ &\Tr(\Omega_n X_n)\\
 \text{s.t.}\quad
 &X_t\succeq0\quad(0\leq t\leq n),\qquad \Tr_{\mathcal Y_1}X_0=I_{\mathcal X_1},\\
 &\Tr_{\mathcal Y_{t+1}} X_t=J_t^\dagger(X_{t-1}\otimes I_{\mathcal X_{t+1}})J_t\qquad(1\leq t\leq n).
 \end{aligned}}
\end{equation}
\end{theorem}
\begin{proof}
In a memory basis $\{\ket e\}$ the Kraus operators are $K_e(U)\coloneqq(I\otimes\bra e)W(U)$.
By~\eqref{short:gram:coeff} we have $\bra e\widehat\Psi_n\ket{\omega_n(U)}=\Tr(\overline U K_e(U))$.
Thus the objective averages $f_U(W)=d^{-2}\sum_e|\Tr(\overline U K_e(U))|^2$ over $U$.
To check the constraints, factor $X_t=\widehat\Psi_t^\dagger \widehat\Psi_t$ and put
\[
 L_0=I,\qquad L_t=(\widehat\Psi_{t-1}\otimes I)J_t\quad(t\geq1),\qquad
 H_t v=\sum_y\ket y\otimes \widehat\Psi_t(v\otimes\ket y).
\]
On $v_t=\ket\psi\otimes\dket Z^{\otimes t}$ we have $L_t v_t=(Z\otimes I)H_{t-1}v_{t-1}$ for $t\geq1$, up to register order.
For a circuit, $H_t v_t=\Psi_t(Z)\ket\psi$, so $W_{t+1}L_t=H_t$ since the $v_t$ span.
Thus $L_t^\dagger L_t=H_t^\dagger H_t$, precisely the trace constraints in~\eqref{short:gram:program}.
Conversely, this equality makes $L_t v\mapsto H_t v$ an isometry on the input span.
Extending it after padding the memory realizes~\eqref{short:gram:coeff} successively for all $t$.
Finally $\Tr X_0=d$ and $\Tr X_t\leq d\Tr X_{t-1}$ since $J_t$ is isometric.
Thus the feasible set is compact and the maximum is attained.
\end{proof}

\subsection{Blocks of the invariant Gram matrices}\label{short:gram:invariant}

Let $A,B\in\U(d)$.
Under $U\mapsto AUB^\dagger$, the vector $\dket U$ transforms by $\overline B\otimes A$.
The conjugated entry $\overline{U_{ab}}$ in~\eqref{short:gram:payoff} fixes the action on the two external registers.
For $i=k+1$ put
\begin{equation}\label{short:gram:action}
 R_k(A,B)=\overline A_{\mathcal X_1}\otimes
 \left.(\overline B\otimes A)^{\otimes k}\right|_{\mathcal Q_k}\otimes
 \begin{cases}
  \overline B_{\mathcal Y_i},&i\leq n,\\
  B_{\mathcal Y_N},&i=N .
 \end{cases}
\end{equation}
For $i\leq n$ the output becomes the next query input, which explains the factor $\overline B$.
For $k\geq1$ the inclusion $J_k$ intertwines the action on $\mathcal X_1\otimes\mathcal Q_k$ with $R_{k-1}(A,B)\otimes A$, so conjugating each $X_k$ by $R_k$ preserves the constraints.
Since $R_n(A,B)\ket{\omega_n(U)}=\ket{\omega_n(AUB^\dagger)}$, it also preserves the average fidelity.
Averaging over $A,B$ gives invariant matrices.
Complex conjugation preserves invariance and feasibility and replaces $U$ by $\overline U$ in the test, so we may take the real parts.

The space $\mathcal Q_k$ consists of vectors fixed by simultaneous permutations of the query pairs.
In~\eqref{short:rep:schur} the only such vectors on the Specht factors pair equal tableaux, by Schur's lemma.
Thus, ordering query outputs before inputs, we have
\begin{equation}\label{short:gram:pair}
 \mathcal Q_k\cong\bigoplus_{\gamma\in\Y_k}\W_\gamma\otimes\overline{\W_\gamma},\qquad
 \ket{\gamma,p,q}=\frac1{\sqrt{d_\gamma}}\sum_{T\in\SYT(\gamma)}
 \ket{\gamma,p,T}\otimes\ket{\gamma,q,T}.
\end{equation}
Applying $U^{\otimes k}$ to the output half of $\dket I^{\otimes k}$ in this real basis gives
\begin{equation}\label{short:gram:query}
 \dket U^{\otimes k}=\sum_{\gamma,p,q}\sqrt{d_\gamma}\,\rho_\gamma(U)_{pq}\ket{\gamma,p,q}.
\end{equation}
Coupling the output index to $\mathcal X_1$ by dual Pieri gives the edge decomposition and its isometries
\begin{equation}\label{short:gram:edge}
 \mathcal X_1\otimes\mathcal Q_k\cong\bigoplus_{(\alpha,\gamma)\in\mathcal E_k}\W_\alpha\otimes\overline{\W_\gamma},
 \qquad
 E_{\alpha\gamma}\ket{a,q}=\sum_{p,r}(D_\gamma^\alpha)_{pr,a}\ket r\otimes\ket{\gamma,p,q}.
\end{equation}
Adding $\mathcal Y_i$ gives copies of $\W_\alpha\otimes\overline{\W_\beta}$ indexed by the ordinary intermediate diagram $\gamma$, with isometries
\begin{equation}\label{short:gram:inclusions}
 B_i^{\alpha\beta;\gamma}=(E_{\alpha\gamma}\otimes I)
 \begin{cases}
  (I\otimes C_\gamma^\beta),&i\leq n,\quad\alpha\to\gamma\to\beta,\\
  (I\otimes D_\gamma^\beta),&i=N,\quad\alpha\to\gamma\leftarrow\beta .
 \end{cases}
\end{equation}
We use the same real matrices on conjugate spaces.
Schur's lemma leaves one matrix $M_i^{\alpha\beta}$ on the copies with labels $\alpha,\beta$.
In this basis we have
\begin{equation}\label{short:gram:scale}
 X_k=\bigoplus_{\alpha,\beta}I_{\W_\alpha}\otimes I_{\overline{\W_\beta}}\otimes M_i^{\alpha\beta},\qquad
 G_i^{\alpha\beta}[\gamma,\gamma']
 \coloneqq s(\beta)\sqrt{d_\gamma d_{\gamma'}}\,M_i^{\alpha\beta}[\gamma,\gamma'] .
\end{equation}
The diagonal congruence from $M_i^{\alpha\beta}$ to $G_i^{\alpha\beta}$ preserves rank and positivity.

\subsection{One balance equation per edge}\label{short:gram:balance}

The edge decomposition in~\eqref{short:gram:edge} is multiplicity-free, so the trace constraints equate one scalar per edge.
On $(\alpha,\gamma)\in\mathcal E_k$ we multiply both scalars by $s(\gamma)d_\gamma$.
Tracing out $\mathcal Y_i$ in~\eqref{short:gram:inclusions} eliminates terms with $\gamma\ne\gamma'$ by Schur's lemma.
For $\gamma=\gamma'$ the trace of the projection onto $\overline{\W_\beta}$ gives $s(\beta)I/s(\gamma)$.
Thus the rescaled scalar of $\Tr_{\mathcal Y_i}X_k$ for $i=k+1$ is
\begin{equation}\label{short:gram:out}
 s(\gamma)d_\gamma\sum_{\beta:\,\gamma\to_L\beta}
 \frac{s(\beta)}{s(\gamma)}M_i^{\alpha\beta}[\gamma,\gamma]
 =\sum_{\beta:\,\gamma\to_L\beta}G_i^{\alpha\beta}[\gamma,\gamma].
\end{equation}
At $k=0$ we have $s(\varnothing)d_\varnothing=1$, so the initial trace constraint gives $G_1=[1]$.
At $k=n$ the arrows $\gamma\to_L\beta$ run over the parents $\beta$ of $\gamma$.

For $i=k+1\leq n$ consider the other side of the next constraint on the edge $(\lambda,\beta)\in\mathcal E_i$.
Separating the last query pair in~\eqref{short:gram:pair} groups the tableaux of $\beta$ by their penultimate diagram $\gamma$.
The $d_\gamma$ tableaux through $\gamma$ contribute $\sqrt{d_\gamma/d_\beta}\,(C_\gamma^\beta\otimes C_\gamma^\beta)$ on the two Weyl factors.
On the input side, projection onto~\eqref{short:gram:inclusions} cancels the second $C_\gamma^\beta$ by orthogonality.
On the output side only $\alpha\to\lambda$ contributes by~\eqref{short:rep:pieri}.
Coupling the external register and the query output in the two orders gives
\begin{equation}\label{short:gram:exchange}
\begin{aligned}
 \sum_{p,r,t}(D_\gamma^\alpha)_{pr,a}(C_\gamma^\beta)_{px,t}(D_\beta^\lambda)_{tr,l}
 &\overset{\mathrm{(i)}}{=}
 \eta_{\alpha\gamma}\eta_{\lambda\beta}
 \sum_{r,t}(C_{\alpha\beta}^{\gamma})_{arx,t}(C_\lambda^\beta)_{lr,t}\\
 &\overset{\mathrm{(ii)}}{=}
 \widehat S_{\lambda\gamma}^{\alpha\beta}(C_\alpha^\lambda)_{ax,l}.
\end{aligned}
\end{equation}
In (i) we use~\eqref{short:cuts:cg} twice.
In (ii) we exchange $r,x$ by~\eqref{short:rep:swap} and use the partial trace
$\sum_{r,t}(C_\nu^\beta)_{jr,t}(C_\lambda^\beta)_{lr,t}
=\delta_{\nu\lambda}\delta_{jl}s(\beta)/s(\lambda)$, again by Schur's lemma.
Since $\eta_{\lambda\beta}^2=s(\lambda)/s(\beta)$, the resulting coefficient is $\eta_{\alpha\gamma}S_{\lambda\gamma}^{\alpha\beta}/\eta_{\lambda\beta}$ as in~\eqref{short:gram:mixed}.

Combining the two factors gives the component of $J_i E_{\lambda\beta}$ in each copy,
\begin{equation}\label{short:gram:separate}
 \bigl((B_i^{\alpha\beta;\gamma})^\dagger\otimes I\bigr)J_i E_{\lambda\beta}
 =\sqrt{\frac{d_\gamma}{d_\beta}}\,
 \widehat S_{\lambda\gamma}^{\alpha\beta}(C_\alpha^\lambda\otimes I).
\end{equation}
Distinct $\alpha$ give orthogonal blocks, and $(C_\alpha^\lambda)^\dagger C_\alpha^\lambda=I$.
The scalar of $J_i^\dagger(X_{i-1}\otimes I)J_i$ on this edge, multiplied by $s(\beta)d_\beta$, is therefore
\begin{equation}\label{short:gram:in}
 \sum_{\alpha,\gamma,\gamma'}\widehat S_{\lambda\gamma}^{\alpha\beta}
 \underbrace{s(\beta)\sqrt{d_\gamma d_{\gamma'}}\,M_i^{\alpha\beta}[\gamma,\gamma']}_{G_i^{\alpha\beta}[\gamma,\gamma']}
 \widehat S_{\lambda\gamma'}^{\alpha\beta}
 =\sum_{\alpha:\,\alpha\to_R\lambda}
 \bigl(\widehat S^{\alpha\beta}G_i^{\alpha\beta}(\widehat S^{\alpha\beta})^{\mathsf T}\bigr)[\lambda,\lambda].
\end{equation}
Equating~\eqref{short:gram:out} at level $i+1$ with~\eqref{short:gram:in} at level $i$ gives the edge constraint in~\eqref{short:gram:blocks}.
Conversely, undoing~\eqref{short:gram:scale} recovers all the trace constraints.

\subsection{The objective and the clean condition}\label{short:gram:clean}

By~\eqref{short:gram:query}, the test vector in~\eqref{short:gram:payoff} contains the matrix entries of $\rho_\gamma(U)\otimes\overline U$ with coefficient $\sqrt{d_\gamma}$.
Decomposing both indices by dual Pieri gives
\begin{equation}\label{short:cuts:target}
 \ket{\omega_n(U)}
 =\sum_{\alpha\in\BR{N}}\sum_{\gamma\in\mathcal C_\alpha}
 \sqrt{d_\gamma}\sum_{a,b}\rho_\alpha(U)_{ab}\, B_N^{\alpha\alpha;\gamma}\ket{a,b}.
\end{equation}
Only equal labels occur because $\rho_\gamma(U)\otimes\overline U$ acts separately on each summand.
The two copies of $D_\gamma^\alpha$ in $B_N^{\alpha\alpha;\gamma}$ carry the same sign, so it cancels.

Write $\chi_\alpha=\Tr\rho_\alpha$ for the character.
For invariant $X_n$, contracting~\eqref{short:cuts:target} at $U$ and $U'$ gives
\begin{equation}\label{short:gram:kernel}
 \frac1{d^2}\bra{\omega_n(U)}X_n\ket{\omega_n(U')}
 =\frac1{d^2}\sum_{\alpha\in\BR{N}}
 \sum_{\gamma,\gamma'\in\mathcal C_\alpha}G_N^{\alpha\alpha}[\gamma,\gamma']\,
 \frac{\chi_\alpha(U^\dagger U')}{s(\alpha)} .
\end{equation}
Indeed, the sum over $a,b$ gives $\Tr(\rho_\alpha(U)^\dagger\rho_\alpha(U'))$, and~\eqref{short:gram:scale} gives $\sqrt{d_\gamma d_{\gamma'}}M_N^{\alpha\alpha}[\gamma,\gamma']=G_N^{\alpha\alpha}[\gamma,\gamma']/s(\alpha)$.
Taking $U'=U$ gives the objective in~\eqref{short:gram:blocks} for every $U$, so \cref{short:gram:thm} completes the proof of \cref{short:gram:reduced}.

For an exact circuit with invariant Gram matrices the left side of~\eqref{short:gram:kernel} is $\braket{e_U}{e_{U'}}$ by~\eqref{short:exact}.
By equality in~\eqref{short:gram:final} the coefficient of each normalized character is $q_\alpha$.
If $q_{(w^d)}=1$, the overlap is $\det(U^\dagger U')^w$.
Thus $\ket{e_U}=\det(U)^w\ket{e_I}$ and a fixed final gate resets the memory.

Conversely, suppose the original circuit is clean with $\ket{e_U}=p(U)\ket0$.
We adapt the phase argument of~\cite[Proposition~4.2]{GASYMO2026inversion}.
For a rank-one orthogonal projector $P$, contraction with the target makes $p((I-P+zP)U)$ a Laurent polynomial on $|z|=1$.
It has unit modulus, so it equals $p(U)z^w$ for some integer $w$.
Indeed, two distinct extreme powers would give a nonzero frequency in the squared modulus.
Continuity of the coefficients and connectedness of the pairs $(P,U)$ make $w$ independent of both.
Applying the identity to the spectral projections of $U$ refined to rank one gives $p(U)=p(I)\det(U)^w$.
Homogeneity under $U\mapsto zU$ gives $n=wd+1$, hence $w\geq0$.

The overlap $\det(U^\dagger U')^w$ is invariant under $(U,U')\mapsto(AUB^\dagger,AU'B^\dagger)$ and under conjugation of both arguments and the value.
It therefore survives both averages in \cref{short:gram:invariant}.
Orthogonality of irreducible characters in~\eqref{short:gram:kernel} forces $q_{(w^d)}=1$, proving the last assertion of \cref{short:cuts:flow}.

% !TEX root = ../main.tex
\section{Exact query counts in finite dimensions}\label{short:finite}

We determine $\nmin(d)$ for every $2\leq d\leq63$ and $\nclean(d)$ for every $2\leq d\leq591$.
For $19\leq d\leq63$, restoring the memory costs between $d+8$ and $d+11$ additional queries.

\begin{center}
\begin{minipage}{\linewidth}
\centering
\setlength{\tabcolsep}{10pt}
\begin{tabular}{@{}ccc@{\hspace{3em}}ccc@{}}
\toprule
$d$ & $\nmin(d)$ & $\nclean(d)$ & $d$ & $\nmin(d)$ & $\nclean(d)$ \\
\cmidrule(r{3em}){1-3}\cmidrule{4-6}
2      & $4$                       & $5$    & 26--38   & $3d-10$ & $4d+1$ \\
3      & $7$                       & $10$   & 39--50   & $3d-9$  & $4d+1$ \\
4--11  & $\lfloor 5d/2\rfloor-1$   & $3d+1$ & 51--57   & $3d-8$  & $4d+1$ \\
12--14 & $3d-7$                    & $3d+1$ & 58--63   & $3d-7$  & $4d+1$ \\
15--18 & $3d-8$                    & $3d+1$ & 64--108  & ---     & $4d+1$ \\
19--25 & $3d-9$                    & $4d+1$ & 109--591 & ---     & $5d+1$ \\
\bottomrule
\end{tabular}
\captionof{table}{Minimum queries for exact and clean transposition.
Dashes indicate unreported values.}
\label{short:finite:table}
\end{minipage}
\end{center}

\subsection{Checking the certificates}
To verify \cref{short:finite:table} in exact arithmetic, run \texttt{python3 -B verify.py} in the ancillary directory.
For the upper bounds we check the edge balances and~\eqref{short:gram:perfect}, setting omitted blocks to zero.
At a crossing set $r=1-\Delta^{-2}$ and write the real Gram matrix of the flow amplitudes as
\begin{equation}\label{short:finite:gram}
 \operatorname{Re}(hh^\dagger)=\begin{pmatrix}x&\sqrt r\,u\\\sqrt r\,u&y\end{pmatrix},\qquad
 \binom{|\widetilde h_1|^2}{|\widetilde h_2|^2}
 =\binom{x/\Delta^2+ry+2ru/\Delta}{rx+y/\Delta^2-2ru/\Delta}.
\end{equation}
Thus rational $x,y,u$ suffice for the certificates, and positivity amounts to $x,y\geq0$ and $xy\geq ru^2$.

For the clean upper bounds we use the periods of \cref{short:upper:period}.
The first sends site $d-1$ to the reversal of $b$ by the same telescoping product as in~\eqref{short:upper:law}.
In the remaining $w-1$ periods each crossing can choose its own phase.
By~\eqref{short:upper:rotation}, the transfer $(x,y)\mapsto(x+t,y-t)$ is possible exactly when
\begin{equation}\label{short:finite:transfer}
 (\Delta^2t+x-y)^2\leq4(\Delta^2-1)xy .
\end{equation}
The certificates reach $b$ for $(d,w)=(18,3),(108,4),(591,5)$.
For $d=591$ the first two of the four remaining periods reach a reversal-invariant distribution.
Reversing time and the order of the sites gives the last two periods, since this preserves~\eqref{short:finite:transfer} and the order in which each site meets its partners.

To prove $\nmin(d)\geq\ell$ we exclude $\ell-1$ queries, since unused calls can act on a discarded register.
For clean circuits we exclude the preceding width $w-1$, since $d$ extra queries on a totally antisymmetric state multiply the output by $\det(U)$.
In each block let $T$ consist of the columns of $S^{\alpha\beta}$ indexed by ordinary intermediate vertices.
Assign a real potential $P$ to the edges and let $D_{\rm in}$ and $D_{\rm out}$ be the diagonal matrices of its input and output values.
The local test is
\begin{equation}\label{short:finite:dual}
 D_{\rm in}\succeq T^{\mathsf T}D_{\rm out}T .
\end{equation}
This implies~\eqref{short:lower:mean} even when $P$ takes both signs.
By~\eqref{short:gram:perfect} a perfect flow is therefore impossible if $P_{\varnothing^-,\varnothing}<\sum_\beta w^+_{\alpha\to\beta}P_{\alpha\beta}$ for every allowed terminal parent $\alpha$.
For a fixed terminal rectangle, each occupied parent must fit inside it since parents grow by one cell per step.
We may therefore restrict~\eqref{short:finite:dual} to inputs with zero amplitude on every forbidden output.

\subsection{Lower bounds with arbitrary final memory}
Through $d=12$ we check dual certificates directly on the full program.
For $13\leq d\leq63$ we exclude $d+m$ queries using a potential for the $m$-query program.
Put $\mathbf c=(1^d)$, $\eta=\mathbf c-\e_d$ and $\rho(\nu)=s(\nu)/s(\nu^-)$ for $\nu_d=0$.
We check a positive potential $P$ against~\eqref{short:finite:dual} and
\begin{equation}\label{short:finite:cap}
 \sum_{\beta\in\Y_m:\,\alpha\to\beta}\frac{w^+_{\alpha\to\beta}}{P_{\alpha\beta}}\leq1
 \quad(\alpha\in\BR{m+1}),\qquad
 R=\max_{\substack{\nu_d=0\\|\nu|\leq m}}d\,\rho(\eta+\nu)P_{\nu^-,\nu}<1 .
\end{equation}

To see why this works, assign each edge $(\alpha,\gamma)$ of the longer program a value
\[
 V_{\alpha\gamma}=
 \begin{cases}
 d\,\rho(\gamma)/R & \alpha\text{ signed},\\
 0 & \alpha\text{ ordinary and }\gamma_d=0,\\
 1/P_{\alpha-\mathbf c,\,\gamma-\mathbf c} & \gamma_d\geq1 .
 \end{cases}
\]
We claim that $\mathbb E_{t+1}[V]\geq\mathbb E_t[V]$.
Indeed, for an ordinary starting vertex only blocks with a positive input value need checking.
Such a block starts with at least $d-1$ nonempty rows and ends with $d$.
Subtracting $\mathbf c$ gives a block of the shorter program with the same swap $S$.
Let $E$ include its ordinary input coordinates, so $T=SE$.
The Schur complement in~\eqref{short:finite:dual} gives
\[
 D_{\rm out}^{-1}\succeq T D_{\rm in}^{-1}T^{\mathsf T}
 \quad\Longrightarrow\quad
 S^{\mathsf T}D_{\rm out}^{-1}S\succeq E D_{\rm in}^{-1}E^{\mathsf T}.
\]
The right side assigns zero to the missing inputs, exactly as required in the longer program.
For a signed input $(\gamma^-,\gamma)$ adding a cell outside row $d$ to obtain $\beta$, Weyl's formula gives $(1-\Delta^{-2})\rho(\beta)=\rho(\gamma)$, so the mean is unchanged.
Adding in row $d$ requires $\gamma=\eta+\nu$ and sends all mass to the edge of value $1/P_{\nu^-,\nu}$, at least $d\,\rho(\gamma)/R$ by~\eqref{short:finite:cap}.

The root has value $1/R>1$, but a perfect flow has terminal mean at most one.
Indeed, only children containing $\mathbf c$ contribute, and subtracting $\mathbf c$ preserves dimensions and gives the sum in~\eqref{short:finite:cap}.
At $d=58$ we obtain $R=368743085171/368750000000$ with $m=108$, excluding $166$ queries.
At $d=59$ we obtain $R=2999351013091/3000000000000$ with $m=110$, excluding $169$ queries.

For $22\leq d\leq63$ we group diagrams by their first few column heights and the number of remaining cells.
Within each group $P$ depends only on the marked column, with one common value for all remaining columns.
The diagonal entries and determinant of the slack in~\eqref{short:finite:dual} are affine in $\Delta^{-2}$ at a crossing, so it suffices to check the extreme gaps in each group.
The ancillary files give the bounds on the gaps and on the dimension ratios in~\eqref{short:finite:cap}.

\subsection{Lower bounds for clean circuits}
The certificates exclude widths $2,3,4$ at $d=3,19,109$, respectively, allowing all paths to the rectangle.
For qutrits, $P$ equals $-16$ at the root and $-15$ on the unique terminal edge.
At $d=109$ we reconstruct $P$ by reflection and correct the rounding error by a linear function of the level.
The supplement proves that the corrected terminal value exceeds the root value by $241/3000000$.

\begin{lemma}[Restriction to a smaller dimension]\label{short:finite:restriction}
If a clean circuit of width $w$ exists in dimension $d$, one exists in every dimension $2\leq r<d$ at the same width.
\end{lemma}
\begin{proof}
Let $J\colon\CC^r\to\CC^d$ be the coordinate inclusion, $A\in\U(r)$ and $Z_A(z)=\diag(zA,I_{d-r})$.
By the phase argument in \cref{short:gram:clean}, up to constant phase the output on $J\ket\psi$ is $z^m JD(A)\ket\psi\otimes\ket0$, where $D(A)=\det(A)^w A^{\mathsf T}$ and $m=wr+1$.
This holds for all $z$ by polynomial continuation from $|z|=1$.
Collect the coefficients on the first $r$ query coordinates into
\[
 E_k(A)=\bigoplus_{t=0}^{wd}[z^k](J^\dagger\otimes I)\Psi_t(Z_A(z))J .
\]
Compare the runs on $Z_A(z)$ and $Z_B(y)$.
Known gates preserve inner products, and the change at each query involves only $I_r-\bar y z B^\dagger A$ on these coordinates.
Telescoping and taking the coefficient of $\bar y^k z^k$ gives, with $E_{-1}=0$,
\[
 E_k(B)^\dagger E_k(A)-E_{k-1}(B)^\dagger(B^\dagger A\otimes I)E_{k-1}(A)
 =\delta_{k0}I_r-\delta_{km}D(B)^\dagger D(A).
\]
Setting $B=A$ and summing through $k=m$ gives $E_m(A)=0$.
Start with the constant isometry $E_0$.
For each $1\leq k<m$ the Gram equalities give a single isometry sending $(A\otimes I)E_{k-1}(A)\ket\psi$ to $E_k(A)\ket\psi$ for all $A,\ket\psi$, as in \cref{short:gram}.
At $k=m$ they give the final isometry from $(A\otimes I)E_{m-1}(A)\ket\psi$ to $D(A)\ket\psi\otimes\ket0$.
\end{proof}

% !TEX root = ../main.tex
\Needspace{12\baselineskip}
\section{Proofs of Section~\ref*{short:upper}}\label{short:proofs:upper}

\subsection{One period}\label[appendix]{short:proofs:prefix}

\begin{proof}[Proof of \cref{short:upper:prefix}]
Let $T$ be the product of all rotations involving site zero on the full grid.
The remaining rotations give a period on sites $1,\ldots,d-1$.
By~\eqref{short:upper:rotation},
\[
 T_{0j}=\frac1{j+1}\prod_{\ell=j+2}^d\sqrt{1-1/\ell^2}=\sqrt{b_j},\qquad
 T_{j0}=-\frac1{j+1}\prod_{\ell=2}^j\sqrt{1-1/\ell^2}=-\frac1{\sqrt{2j(j+1)}}\quad(j>0).
\]
Write $b^{(h)}$ for~\eqref{short:upper:law} in dimension $h$.
Deleting the first entry of $T\e_0$ leaves a multiple of $\sqrt{b^{(d-1)}}$.

Take $v$ supported on sites $r,\ldots,d-1$ with $v\perp\sqrt b$.
Then $(Tv)_0=0$ and all later rotations leave site zero unchanged.
This suffices for $r=0$.
For $r>0$, sites $1,\ldots,r-1$ also stay empty since they met site zero while it was empty.
Moreover $Tv\perp T\e_0$ since $v_0=0$.
Deleting site zero therefore gives the same hypotheses in dimension $d-1$ with $r$ reduced by one.
By induction the period maps this subspace into the output tail $r+1,\ldots,d-1$, hence onto it by dimension.
By orthogonality the output mass there is the squared norm of the projection of $\sqrt a$ onto the original subspace, which is~\eqref{short:upper:prefixeq}.
\end{proof}

\subsection{Translation}\label[appendix]{short:proofs:translation}

Recall that $a(s)$ is obtained by integrating the translated density $\rho(x-s)/Z_s$ over the grid intervals in~\eqref{short:upper:sites}.
The shift $v(s)$ in~\eqref{short:upper:shift} accounts for the gap $\Delta_r=x_{r+1}-x_r$ at each relevant site.

\begin{proof}[Proof of \cref{short:upper:move}]
Since $8g'/g$ is nonincreasing and takes values in $[-1,1]$, both factors in $e^x\rho(x)=e^x g(x)^8(1-8g'(x)/g(x))^2/4$ are nondecreasing.
Integrating $\rho(x+z)\geq e^{-z}\rho(x)$ for $x,z\geq0$ gives $a_{\geq r}(\ln A)\geq\min\{1,Ae^{-x_r}\}\geq a_{\geq r}$.

For $0\leq r<d-1$ put $y=x_r-s$.
Cauchy--Schwarz on each interval $[x_j,x_{j+1})$ gives
\[
 \frac1{\sqrt{b_{\geq r}}}\sum_{j\geq r}\sqrt{Z_s a_j(s)b_j}
 \geq \int_y^\infty e^{(y-x)/2}\sqrt{\rho(x)}\,\mathrm dx=C(y)=g(y)^4 .
\]
The mass lost in the shift is bounded by the squared overlap,
\begin{equation}\label{short:upper:integral}
 \int_y^{y+v(s)+\Delta_r}\rho(x)\,\mathrm dx\leq g(y)^8 .
\end{equation}
For $y\leq-6$ the integral vanishes since $v(s)+\Delta_r\leq4+\ln4<6$.
For $y\geq D$ the entire tail has mass $g(y)^8$.
Otherwise~\eqref{short:upper:shift} gives $v(s)+\Delta_r\leq L$ and \cref{short:upper:window} applies.
Consequently
\[
 Z_s a'_{\geq r+1}
 \overset{\mathrm{(i)}}{\leq}\int_y^\infty\rho-g(y)^8
 \overset{\mathrm{(ii)}}{\leq}\int_{y+v(s)+\Delta_r}^\infty\rho
 \overset{\mathrm{(iii)}}{\leq} Z_s a_{\geq r+1}(s-v(s)).
\]
In (i) we use~\eqref{short:upper:prefixeq} and the lower bound on the overlap.
In (ii) we subtract the mass in~\eqref{short:upper:integral}.
In (iii) we use $y+v(s)+\Delta_r=x_{r+1}-(s-v(s))$ and $Z_{s-v(s)}\leq Z_s$.
\end{proof}

\begin{proof}[Proof of \cref{short:upper:window}]
Expanding~\eqref{short:upper:profile} gives
\[
 \int_y^{y+L}\rho-g(y)^8
 =\frac14\int_y^{y+L}\bigl(g^8+64g^6(g')^2\bigr)
 -\frac{g(y)^8+g(y+L)^8}{2}.
\]
Since $g(D-x)=g(x)$, reflection lets us assume $y+L/2\leq D/2$.
First let $y\geq0$, so $[y,y+L]\subset[0,D]$.
Put $t=8g'(y)/g(y)\in[0,1]$ and $u(z)=g(y+z)/g(y)$.
For $0\leq z\leq L$ we have
\[
 \begin{aligned}
 u(z)-8u'(z)
 &\overset{\mathrm{(i)}}{=}u(z)-t+\frac{\epsilon}{8}\int_0^z u(x)\,\mathrm dx\\
 &\overset{\mathrm{(ii)}}{\leq}1-t+tz/8+\frac{\epsilon}{8}\bigl(z+tz^2/16\bigr)\\
 &\overset{\mathrm{(iii)}}{\leq}(1+5\epsilon/4)(1-t+tz/8).
 \end{aligned}
\]
In (i) we integrate $u''=-\epsilon u/64$ with $u'(0)=t/8$.
In (ii) we use concavity to bound $u(x)$ by $1+tx/8$.
In (iii) we use $z\leq4$ and $z/8\leq1-t+tz/8$.
It follows that
\[
 \frac{\rho(y+z)}{g(y)^8}\leq\frac4L F_t(z),\qquad
 F_t(z)=\tfrac14(1+tz/8)^6(1-t+tz/8)^2 .
\]
This bound also holds for $y<0$ with $t=1$.
Indeed, for $y+z>0$ apply the bound at zero and use $F_1(y+z)\leq e^y F_1(z)$, since $(\ln F_1)'=2/z+6/(8+z)\geq1$ on $(0,4]$.

Since $F_t$ is nondecreasing, $(4/L)\int_0^L F_t\leq\int_0^4 F_t$.
Expanding the latter integral gives
\[
 1-\int_0^4 F_t(z)\,\mathrm dz
 =\sum_{j=2}^8\binom8j(t/2)^j\left(\frac12-\frac1{j+1}-\frac{j}{14}\right)
 \geq t^4\left(1-\int_0^4 F_1(z)\,\mathrm dz\right)\geq0 .
\]
Only the terms with $j>4$ have negative coefficients.
Finally $F_1'\geq F_1$ gives $\int_0^4 F_1\leq F_1(4)<1$.
\end{proof}

\subsection{Number of periods}\label[appendix]{short:proofs:width}

\begin{proof}[Proof of~\eqref{short:upper:width} for \cref{short:upper:theorem}]
The grid spacing is $\Delta_r=\ln(1+1/(r+1))+\ln(1+1/(d-r-1))\leq\ln4$ by~\eqref{short:upper:grid}.
If $\Delta_r>\epsilon$, then $r+1$ or $d-r-1$ is below $2/\epsilon$.
Since $x_r\leq2\ln(r+1)$ and $2\Lambda-x_r\leq2\ln(d-r)$, such $x_r$ lie within $O(\ln(1/\epsilon))$ of $0$ or $2\Lambda$.
A gap of this size affects~\eqref{short:upper:shift} only for $x_r-D<s<x_r+6$.
These shifts lie in two intervals of total length $O(D+\ln(1/\epsilon))$.
Since every shift is at least $L-\ln4$, bounded away from zero, at most $O(D+\ln(1/\epsilon))$ periods are exceptional.
All other periods shift by $4-O(\epsilon)$.
The total distance is $\ln A+D+O(1)$, so uniformly for $1\leq A\leq d^2$ we obtain
\[
 w_d(A)=\tfrac14\ln A+O(\epsilon\Lambda+D+\ln(1/\epsilon))
       =\tfrac14\ln A+O(\Lambda^{1/3}).
 \qedhere
\]
\end{proof}

% !TEX root = ../main.tex
\Needspace{14\baselineskip}
\section{Proofs of Section~\ref*{short:lower}}\label{short:potential}

% !TEX root = ../main.tex
We prove \cref{short:analytic} in two steps.
A random walk gives the limiting case $\tau=0$, where $\sigma_\tau(z)$ becomes $z$.
We then smooth the resulting map $\pi$ and change coordinates to treat $\tau>0$.

\subsection{A random walk on a curve}\label[appendix]{short:walker}

\begin{lemma}[The limiting inequality]\label{short:walker:lemma}
For $m\geq2$ there is a permutation-equivariant, coordinatewise nondecreasing map $\pi\colon\RR^m\to\RR^m$, $1$-Lipschitz in the maximum norm, such that
\begin{equation}\label{short:walker:goal}
 |\pi_i-x_i|\leq2(m-1),\qquad
 |\pi_j-\pi_i|\leq\sigma(|x_j-x_i|)\sqrt{\partial_j\pi_i\,\partial_i\pi_j}
 \quad\text{almost everywhere}.
\end{equation}
\end{lemma}

For two marks at distance $z=x_2-x_1>0$, the shifts discussed after \cref{short:analytic} give $\pi_1=x_1+f(z)$ and $\pi_2=x_2-f(z)$.
Indeed, $f(z)=2\coth(z/4)-z/(2\sinh^2(z/4))$ satisfies $z-2f=\sigma(z)f'$ and $f(z)=z/3+O(z^3)$ near zero.

\begin{proof}
For $m$ marks at positions $x_1,\ldots,x_m$ define the profile $u$ by
\begin{equation}\label{short:walker:profile}
 p_i(s)\coloneqq\frac1{1+e^{(s-x_i)/2}},\qquad
 g_i\coloneqq p_i(1-p_i)=-2p_i',\qquad
 u(s)\coloneqq s+\sum_i(4p_i(s)-2).
\end{equation}
Each mark lowers $u$ by a smooth step of height four.
Since $u'=1-2\sum_i g_i$ and $g_i\leq1/4$, two marks give an increasing profile.
For more marks we average over walks that skip decreasing intervals.

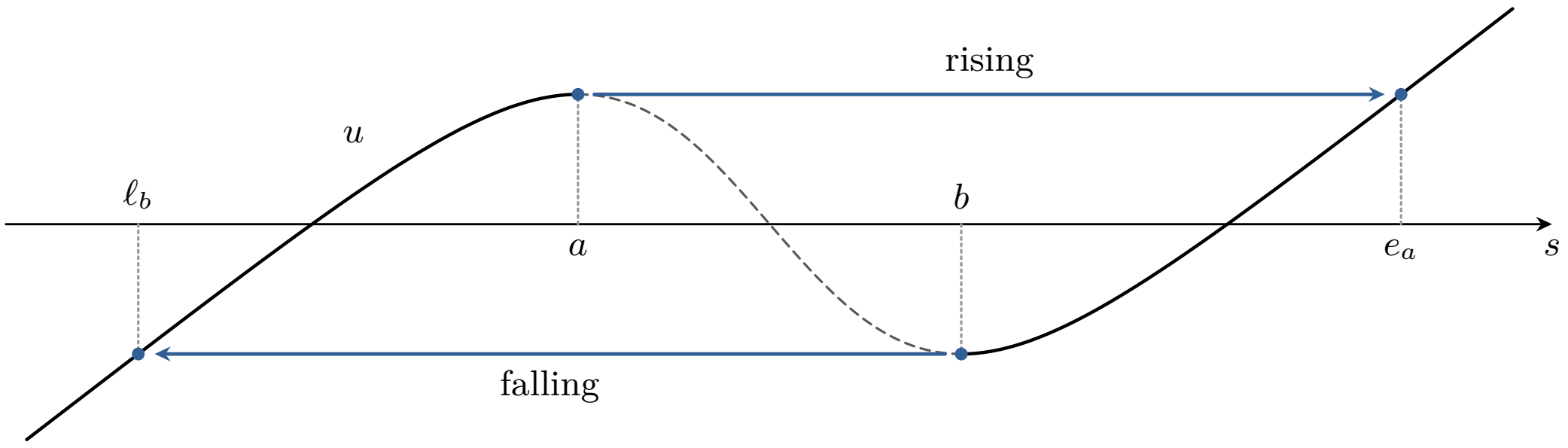
\begin{figure}[ht]
\centering
% !TEX root = ../main.tex
% The profile of five coincident marks and the two jumps of the walker.
\begin{tikzpicture}[inv figure,x=.408cm,y=.315cm,
  jump/.style={inv arrow,draw=invAccent,line width=.9pt},
  declare function={prof(\x)=\x+20/(1+exp(\x/2))-10;}]
  \def\turn{4.12687414}
  \def\back{13.59680631}
  \draw[inv arrow] (-16.45,0)--(16.85,0) node[below] {$s$};
  \foreach \x/\y in {-\turn/3.61909,\turn/-3.61909,-\back/-3.61909,\back/3.61909}
    \draw[invGrid,densely dotted,line width=.62pt] (\x,0)--(\x,\y);
  \draw[invMuted,dash pattern=on 2.4pt off 1.65pt,line width=.6pt,smooth,domain=-\turn:\turn,samples=60] plot (\x,{prof(\x)});
  \draw[line width=.84pt,smooth,domain=-16:-\turn,samples=80] plot (\x,{prof(\x)});
  \draw[line width=.84pt,smooth,domain=\turn:16,samples=80] plot (\x,{prof(\x)});
  \draw[jump] (-\turn+.35,3.61909)--(\back-.35,3.61909) node[midway,above] {rising};
  \draw[jump] (\turn-.35,-3.61909)--(-\back+.35,-3.61909) node[midway,below] {falling};
  \foreach \x/\y in {-\turn/3.61909,\turn/-3.61909,-\back/-3.61909,\back/3.61909}
    \fill[invAccent] (\x,\y) circle(1.6pt);
  \node[above] at (-\back,0) {$\ell_b$};
  \node[below] at (-\turn,0) {$a$};
  \node[above] at (\turn,0) {$b$};
  \node[below] at (\back,0) {$e_a$};
  \node[left] at (-8.40,2.50) {$u$};
\end{tikzpicture}%
\caption{Five marks at zero.
On an upward run the walker jumps from $a$ to $e_a$ at height $u(a)$, and on a downward run from $b$ to $\ell_b$ at height $u(b)$.
The dashed part of the profile is never visited.}
\label{short:walker:figure}
\end{figure}

A walker at height $y$ stands at $s$ with $u(s)=y$.
Its height alternately rises and falls at unit speed for independent exponential times of mean four.
It takes the first point at the new height to its right on a rise and to its left on a fall, jumping at local extrema (\cref{short:walker:figure}).
There are finitely many extrema since $u'$ is rational in $e^{s/2}$.

Start a run at height $y$ in a uniform direction $\varepsilon\in\{+1,-1\}$.
Sample the preceding run lengths back to the infinite past.
They determine the present position $X$ almost surely.
Indeed, some past upward run exceeds $4m$ and hence reaches the leftmost point of its final height from any start, since $|u(s)-s|\leq2m$.
Write $\langle\cdot\rangle=\int_{\RR}\mathbb E[\cdot]\,\mathrm dy$.
For fixed lengths and directions the countably many endpoint heights are translates of $y$, so almost surely none is a critical value.
First arrival at a regular height lies on an increasing branch.
Thus the walker passes every interior point of the swept interval strictly inside the run, even in a jump.
If $X'$ is the end position, the law under this measure is invariant from one run to the next, since shifting $y$ by the signed run length preserves Lebesgue measure.
For integrable $q$ and current run length $L_0$ we have
\begin{equation}\label{short:walker:occupation}
 \langle q(X,\varepsilon)\rangle
 =\langle q(X',-\varepsilon)\rangle
 =\tfrac14\left\langle\int_0^{L_0}q(X_t,-\varepsilon)\,\mathrm dt\right\rangle .
\end{equation}
The second equality holds because the exponential density is one quarter of its survival probability.
The identity also holds for two walkers driven by the same heights on different profiles.

Set
\begin{equation}\label{short:walker:map}
 \pi_i=\langle p_i(X)-\mathbf1_{y<0}\rangle
 =\tfrac12\int_{\RR}g_i(s)\,\widetilde u(s)\,\mathrm ds,\qquad
 \widetilde u(s)=\langle\mathbf1_{X\leq s}-\mathbf1_{y<0}\rangle .
\end{equation}
Integrating $-p_i'$ gives the identity since $|X-y|\leq2m$.
For increasing $u$ we have $\widetilde u=u$.
Raising $u$ moves the walker weakly left after a long upward run, and continuity preserves this order at each subsequent first passage in either direction.
Thus increasing $x_j$ raises $\widetilde u$ and $p_j$, so each $\pi_i$ is nondecreasing in $x_j$.
Permuting the marks permutes the coordinates of $\pi$, and translating the graph by $(c,c)$ adds $c$ to each $\pi_i$.
Hence $\pi$ is $1$-Lipschitz in the maximum norm.
The increasing profiles $s+4p_i(s)-2\pm2(m-1)$ bound $u$ and therefore $\widetilde u$.
Averaging against the density $g_i/2$, symmetric about $x_i$, gives the first bound in~\eqref{short:walker:goal}.

To estimate $\partial_j\pi_i$, we track how raising $x_j$ changes the time at which the walker passes a point $s$.
On the interval $I$ swept out in a run the passage height $M(s)$ is the maximum of $u$ between $X$ and $s$ on ascent and the minimum on descent.
Let $a(s)$ attain this extremum.
On continuous pieces $a(s)=s$ and $M'=u'$.
Across a jump $a(s)$ is the departure point and $M'=0$.
Thus $\mathrm dt=M'(s)|\mathrm ds|$.

The optimizer is unique for almost every $x$, run and $s$.
A tie between interior extrema persists on a subinterval with rational endpoints.
On each such interval the extreme value is Lipschitz in $x$, hence differentiable almost everywhere.
Its gradient must then equal $(2g_j)_j$ at every optimizer by comparison with the value there.
Two optimizers would have every $x_j$ at their midpoint, a null set.
Endpoint ties are negligible since $y$ and $u(s)$ almost surely avoid critical values and each other.

For $i\ne j$ we claim
\begin{equation}\label{short:walker:response}
 4\partial_j\pi_i\ \geq\
 \left\langle\int_I g_i(s)g_j(a(s))\,\mathrm ds\right\rangle .
\end{equation}
Raise $x_j$ by $\delta>0$, so $X_t^\delta\leq X_t$.
By~\eqref{short:walker:occupation} four times the increase in $\pi_i$ equals
\[
 \frac12\left\langle\int_{\RR}g_i(s)\int_0^{L_0}
 \mathbf1_{X_t^\delta\leq s<X_t}\,\mathrm dt\,\mathrm ds\right\rangle .
\]
For interior $s$ the new extremum on the old interval between $X$ and $s$ is $M(s)+2\delta g_j(a(s))+o(\delta)$.
Indeed, compactness and uniqueness force the new optimizers to converge to $a(s)$, so evaluating at the old and new optimizers gives the same first variation.
On ascent the new walker starts further left, so it must reach at least this height to pass $s$.
On descent it either starts left of $s$ or minimizes over a smaller interval and therefore passes $s$ at least this much earlier.
Since the original passage lies strictly inside the run, both cases give at least $2\delta g_j(a(s))+o(\delta)$ additional time to the left of $s$.
Divide by $\delta$ and apply Fatou's lemma along a fixed sequence $\delta\downarrow0$, discarding the countable union of exceptional null sets, to obtain~\eqref{short:walker:response}.

We now prove the second inequality in~\eqref{short:walker:goal} for a fixed pair $x_i<x_j$.
By translation take $x_i=-x_j<0$ and put $h=x_j/2$, $C=\cosh h$, $\theta=\tanh^2 h$.
Define
\[
 G(s)=\frac C{C+\cosh(s/2)},\qquad t(s)=\frac{\sinh(s/2)}{C+\cosh(s/2)} .
\]
Then $(p_j-p_i)/\sigma(x_j-x_i)=G/(4C^2)$ and $g_i g_j=G^2/(4C^2)$.
By~\eqref{short:walker:occupation} $(\pi_j-\pi_i)/\sigma(x_j-x_i)$ equals $\langle\int_I G M'\,\mathrm ds\rangle/(16C^2)$.
Taking the geometric mean of~\eqref{short:walker:response} and its reverse and applying Cauchy--Schwarz pairs the integrands into $G(s)G(a(s))/(4C^2)$.
It thus suffices to show
\begin{equation}\label{short:walker:residual}
 \left\langle\int_I G(s)\bigl[G(a(s))-M'(s)\bigr]\,\mathrm ds\right\rangle\geq0 .
\end{equation}

To redistribute contributions between continuous pieces and jumps, introduce integrable piecewise smooth auxiliary functions $\phi_\pm$ on the increasing branches.
They satisfy
\begin{equation}\label{short:walker:invariance}
 \left\langle\phi_\varepsilon(X')-\phi_\varepsilon(X)
 +\tfrac14\int_I(\phi_{-\varepsilon}-\phi_\varepsilon)M'\,\mathrm ds\right\rangle=0 .
\end{equation}
Indeed, the integral term averages to $\langle\phi_{-\varepsilon}(X')-\phi_\varepsilon(X')\rangle$ by the exponential law.
The sum then vanishes by invariance from one run to the next.
The functions $\phi_\pm$ below decay exponentially.
All integrals converge since a run visits each position at most once and $s\in I$ requires $|y-s|\leq 2m+L_0$.
To make each continuous part and each jump $a\to e$ contribute nonnegatively it suffices that
\begin{align}
 G(G-u')+\varepsilon\phi_\varepsilon'+\tfrac14 u'(\phi_{-\varepsilon}-\phi_\varepsilon)&\geq0,\label{short:walker:continuous}\\
 G(a)\left|\int_a^e G\,\mathrm ds\right|+\phi_\varepsilon(e)-\phi_\varepsilon(a)&\geq0.\label{short:walker:jump}
\end{align}

The case of two marks determines $\phi_\pm$ on continuous pieces.
Write $u'=\lambda-\nu$, where $\lambda=1-2g_i-2g_j$ and $\nu=2\sum_{l\ne i,j}g_l\geq0$.
Direct differentiation gives
\begin{equation}\label{short:walker:identities}
 t^2=1-2G+\theta G^2,\qquad \lambda=t^2+\theta G^2,\qquad
 2t'=G(1-\theta G),\qquad 2G'=-tG .
\end{equation}
For two marks $\nu=0$ and there are no jumps.
To get equality in both directions in~\eqref{short:walker:continuous}, addition requires $(\phi_--\phi_+)'=2G(G-\lambda)=4(tG)'$.
Substituting the difference $4tG$ gives the primitives
\[
 \Phi_\varepsilon=G(1-\varepsilon t)^2+\tfrac13\theta G^3,\qquad
 \Phi_\varepsilon'=\varepsilon G(\lambda-G)-t\lambda G .
\]
The other marks make the left side of~\eqref{short:walker:continuous} equal to $(1-\varepsilon t)G\nu\geq0$.

We next bound the change in $\Phi_\varepsilon$ at a jump.
Reflection exchanges the two directions, so consider an upward jump $a<e$.
Put $r=\sqrt{1-t^2}$ and $K=rG\max(-t,0)^2$.
We claim that for any $a<e$,
\begin{equation}\label{short:walker:jumpbound}
 G(a)\int_a^eG\,\mathrm ds+\Phi_+(e)-\Phi_+(a)\geq K(e)-K(a).
\end{equation}
The derivative of the left side in $e$ is $G(e)[G(a)-G(e)+(1-t(e))\lambda(e)]$, nonnegative for $|e|\geq|a|$.
Since $K$ vanishes on the positive half-line, it remains to consider $a<0$, $|e|\leq|a|$.
Write $r=r(a)$, $R=r(e)\geq r$ and $q=1-t(e)$, so $R^2=2q-q^2$.
By~\eqref{short:walker:identities}, $\int_a^e G\geq2(t(e)-t(a))$ and $G(e)/G(a)\geq R^2/r^2$ since $r^2=G(2-\theta G)$.
Dropping the nonnegative cubic increment, the left side minus the right side of~\eqref{short:walker:jumpbound} is at least
\begin{align*}
 &G(e)\bigl[q^2-R(q-1)_+^2\bigr]-G(a)(2q-r^2)+K(a)\\
 &\quad\geq\frac{G(a)}{r^2}
 \left[(q^2-r^2)(R^2-r^2)+r^3(1-r^2)-R^3(q-1)_+^2\right],
\end{align*}
where $z_+=\max(z,0)$ and the coefficient of $G(e)$ is nonnegative.
For $q\geq1$ the bracket is nonnegative since $1-r^2\geq(q-1)^2$, $q^2-r^2\geq2(q-1)^2$ and $R^3-r^3\leq2(R^2-r^2)$.
For $q\leq1$ only $q<r$ needs checking.
Using $2qr\leq q^2+r^2$ gives
\[
 (r^2-q^2)(R^2-r^2)\leq(r^4-q^4)(1-r)/r\leq r^3(1-r^2).
\]

Finally, on the increasing parts of $u$ set
\[
 \chi=G(r-u')_+(t^2-u')_+,\qquad
 \phi_\varepsilon=\Phi_\varepsilon-\mathbf1_{\varepsilon s<0}\chi .
\]
The factor $(r-u')_+$ allows the correction to reach $K$ when a jump starts, while $(t^2-u')_+$ ensures that~\eqref{short:walker:continuous} still holds.
The correction is continuous at zero.
For an upward jump the subtracted term is at most $K$, with equality at departure since $u'(a)=0$.
Thus~\eqref{short:walker:jumpbound} implies~\eqref{short:walker:jump}.
By reflection it remains to check~\eqref{short:walker:continuous} for $s<0$.
Write $v=-t$.
Since $t^2-u'=\nu-\theta G^2\leq\nu$ and $u'(r-u')_+\leq r^2/4\leq(1+t)/2$, we have $u'\chi/4\leq(1+t)G\nu$ for the downward direction.
For the upward direction, $|g_l'|\leq g_l/2$ gives $u''\geq-1/2$ on the increasing parts and $(t^2-u')'=\nu'+\theta tG^2\leq\nu/2$.
Also $G'=vG/2$ and $r'=vt'/r\leq v/4$ by~\eqref{short:walker:identities}.
The product rule now gives $\chi'\leq(v/2+v/4+1/2+1/2)G\nu\leq(1-t)G\nu$.
This proves~\eqref{short:walker:continuous}, hence~\eqref{short:walker:residual} and~\eqref{short:walker:goal}.
\end{proof}

% !TEX root = ../main.tex
\subsection{Smoothing and the change of coordinates}\label[appendix]{short:appendix:window}

\begin{proof}[Proof of \cref{short:analytic}]
For $\pi$ from \cref{short:walker:lemma} set $\widehat\pi(x)\coloneqq\mathbb E\,\pi(x+\xi)$ with independent $\xi_i$ uniform on $[-\rho,\rho]$.
Since $\pi$ is $1$-Lipschitz, $|\widehat\pi_i(x)-\pi_i(x)|\leq\rho$.
The derivatives $J_{ij}=\partial_j\widehat\pi_i$ are averages of derivatives in $[0,1]$, hence $O(1/\rho)$-Lipschitz in each coordinate by shifting the averaging interval.
We claim that, for $z=x_j-x_i>0$,
\begin{equation}\label{short:lower:smooth}
 \frac{|\widehat\pi_j-\widehat\pi_i|}{\sigma(z)}
 \leq\sqrt{J_{ij}J_{ji}}+O(\rho).
\end{equation}

The only difficulty is that $z$ may be much smaller than $\rho$.
The divided difference $A(x)=(\pi_j-\pi_i)/z$ extends to a uniformly Lipschitz function in the maximum norm.
Indeed, $\widetilde u$ is nondecreasing in $s$ and in each $x_i$, and translating all $x_i$ by $c$ replaces $\widetilde u(s)$ by $c+\widetilde u(s-c)$.
Thus it is $1$-Lipschitz separately in $s$ and in $x$.
By~\eqref{short:walker:map}, $A$ averages the derivative of $\tfrac12\int g(s-b)\widetilde u(s)\,\mathrm ds$ over $b$ between $x_i$ and $x_j$, where $g(s)=1/(4\cosh^2(s/4))$.
That derivative is $-\tfrac12\int g'(s)\widetilde u(s+b)\,\mathrm ds$, uniformly Lipschitz since $g'$ is integrable.
Now $Z=z+\xi_j-\xi_i$ gives $\widehat\pi_j-\widehat\pi_i=\mathbb E[Z A(x+\xi)]$.
By symmetry $\mathbb E[(Z-z)A(x+\xi)]$ vanishes at $z=0$, so it is $O(\rho z)$.
Since $|A|\leq1$ and $z/\sigma(z)$ is Lipschitz, the left side of~\eqref{short:lower:smooth} is at most $\mathbb E|ZA(x+\xi)/\sigma(Z)|+O(\rho)$.
Apply~\eqref{short:walker:goal} and Cauchy--Schwarz.

For the change of coordinates, let $h$ be a possibly random smooth increasing function on $[0,T]$ with $h(0)=0$, $h'\leq a$, $\mathbb E h(s)\geq as-B$ and $\mathbb E\|h''\|_\infty=O(1/\rho)$.
Apply it to each coordinate and set $F_i(x)=\mathbb E\,\widehat\pi_i(h(x))$.
All claims of \cref{short:analytic} except~\eqref{short:lower:cone} follow from the chain rule and~\eqref{short:walker:goal}.
Put
\[
 D_h=|\widehat\pi_j(h(x))-\widehat\pi_i(h(x))|,\qquad
 \Gamma_h=\frac{\sigma(z)\sqrt{h'(x_i)h'(x_j)}}{\sigma(h(x_j)-h(x_i))}.
\]
Exchanging coordinates $i,j$ gives $D_h\leq h(x_j)-h(x_i)$ by the Lipschitz bound.
With $J$ evaluated at $h(x)$ and $h'_i=h'(x_i)$, we have
\[
 \mathbb E[\Gamma_hD_h]
 \overset{\mathrm{(i)}}{\leq}\sigma(z)\left(\mathbb E\sqrt{h'_jJ_{ij}\,h'_iJ_{ji}}+O(\rho)\right)
 \overset{\mathrm{(ii)}}{\leq}\sigma(z)\left(\sqrt{\partial_j F_i\,\partial_i F_j}+O(\rho)\right).
\]
In (i) we use~\eqref{short:lower:smooth} at $h(x)$ and $h'\leq1$.
In (ii) we use Cauchy--Schwarz and the chain rule.
By convexity of $\sigma_\tau$ on $[0,\infty)$ it therefore suffices to show
\begin{equation}\label{short:window:gain}
 \mathbb E[\sigma_\tau(D_h)-D_h]\leq\mathbb E[(\Gamma_h-1)D_h].
\end{equation}

For $a=1/(1+\tau)$ take $h(s)=as$.
Since $\sigma_\tau(D)/D$ is increasing, we need only $\sigma_\tau(az)/(az)\leq a\sigma(z)/\sigma(az)$.
This follows from $(\sinh u/u)(\sinh v/v)\leq\sinh(u+v)/(u+v)$ at $u=az/2$, $v=\tau u$, which in turn follows from $\coth t\geq1/t$ for $t>0$.

For the second choice $a=1$ we can afford to lose only $O(\tau^2 T)$ in length.
The series for $\sinh$ gives
\[
 \sigma_\tau(D)-D\leq\tau^2D^3 e^{\tau D/2}/24 .
\]
For bounded $D$ a contraction by $\lambda=1-K\tau^2$ suffices.
For large $D$ the key observation is that shortening a segment between two marks by $b$ can increase $\Gamma$ exponentially in $b$.

For $t,b\geq0$ put $\omega=e^{-b}$, $\theta_s=(1+e^{s-t})^{-1}$ and define
\[
 \varphi(s)=s+\ln(\omega+(1-\omega)\theta_s)+\mathrm{const},\qquad \varphi(0)=0 .
\]
Then $s-b\leq\varphi(s)\leq s$, $0<\varphi'\leq1$ and $|\varphi''|\leq1/4$ by writing the logarithm as $\ln(1+\omega e^{s-t})-\ln(1+e^{s-t})$.
For any $x<y$ the identity $e^y\theta_y-e^x\theta_x=(e^y-e^x)\theta_x\theta_y$ gives
\[
 \Gamma_\varphi(x,y)=
 \frac{\sqrt{(\omega+(1-\omega)\theta_x^2)(\omega+(1-\omega)\theta_y^2)}}
 {\omega+(1-\omega)\theta_x\theta_y}\geq1 .
\]
If $[t,t+b]\subseteq[x,y]$, then $\theta_x\geq1/2$ and $\theta_y\leq\omega$, so $\Gamma_\varphi\geq e^{b/2}/4$.

After the contraction by $\lambda$, compose a Poisson number $\nu$ of independent maps $\varphi$, with mean count $\tau^2 T$, $t$ uniform on $[0,T]$ and $b$ independent exponential of mean four.
The resulting $h$ has $\mathbb E h(s)\geq s-(K+4)\tau^2 T$ and $\|h''\|_\infty\leq\nu/4$.
The factors $\Gamma$ multiply under composition, each evaluated at the current pair.
All are at least one, so $\Gamma_h-1$ dominates the sum of their increments above one.

Fix a large absolute $D_0$.
For $D_h\leq D_0$ the initial contraction alone gives~\eqref{short:window:gain} pointwise for sufficiently large $K$ and then sufficiently small $\tau$.
Indeed $D_h\leq z$ and the power series gives
\[
 \frac{\lambda\sigma(z)}{\sigma(\lambda z)}-1
 \geq(1-\lambda^2)(1-z/\sigma(z))\geq c K\tau^2\min(z^2,1).
\]

For larger distances insert one more independent map $\varphi^+$ at a uniformly chosen position among the random maps to form $h^+$.
Since $k\Pr[\nu=k]=\tau^2 T\Pr[\nu=k-1]$,
\[
 \mathbb E\sum_{\varphi}(\Gamma_\varphi-1)D_h
 =\tau^2T\,\mathbb E[(\Gamma_{\varphi^+}-1)D_{h^+}].
\]
Condition on $h$ and the insertion position.
The current distance is at least $D=D_h$, since the subsequent maps are contractions.
The insertion decreases each final coordinate by at most $b$.
By monotonicity and the Lipschitz bound, $0\leq\widehat\pi_i(h(x))-\widehat\pi_i(h^+(x))\leq b$ for each $i$, so $D_{h^+}\geq D-b$.
For $D>D_0$, the event $D/4\leq b\leq D/4+1$ has probability $(1-e^{-1/4})e^{-D/16}$.
Given this event the segment fits between the current points with probability at least $D/(2T)$.
Then $\Gamma_{\varphi^+}-1\geq e^{D/8}/8$ and $D_{h^+}\geq D/2$.
Thus the conditional contribution including $\tau^2 T$ is at least $c'\tau^2D^2e^{D/16}$ for an absolute $c'>0$.
For $\tau\leq1/16$ and $D_0$ sufficiently large this dominates $\tau^2 D^3e^{\tau D/2}/24$.
This proves~\eqref{short:window:gain}.
\end{proof}

\subsection{Monotonicity under a query}\label[appendix]{short:proofs:transfer}

Recall from~\eqref{short:lower:coords} and~\eqref{short:lower:exponential} that mark $i$ uses coordinate $i^*=\min\{i,m-2\}$ and that $P_i=e^{\tau R_i}$.
We check the matrix inequality~\eqref{short:lower:matrix} for this choice of potential.

\begin{proof}[Proof of \cref{short:lower:transfer}]
We use the same formula for the unused input at a signed crossing.
For fixed $i$, decreasing a count and increasing the level cannot increase $P_i$.
A scalar step keeps the label or moves it from $i$ to $i+1$ in the same row.
In the latter case no row of the parent has length $i+1$, so $c_i=c_{i+1}$ and the two input-level potentials coincide by equivariance.
This proves monotonicity for scalar steps and for crossings with $P_i=P_j$.

Consider a crossing with $i<j$ and $P_i\ne P_j$.
Then $i=i^*$ and $k=c_i<l=c_{j^*}\leq c_j$, since equal coordinates would give equal potentials.
Put $z=\ell(l)-\ell(k)$ and $J_{rs}=\partial_s F_r(x)$.
When cell $j$ is added, $R_i$ drops by at least $\delta_i$, and when cell $i$ is added, $R_j$ drops by at least $\delta_j$, where
\[
 \delta_i=\ell'(l)(J_{i j^*}+\eta/2),\qquad
 \delta_j=\ell'(k)(J_{j^* i}+\eta/2).
\]
To see this for a retained coordinate, integrate the corresponding derivative of $F$ plus $\eta$ over one step.
By~\eqref{short:mobius}, the step at $l$ has length $\ell'(l)(1+O(1/L))$ and the derivative varies by $O(1/(\rho L))=O(\Lambda^{-5})=o(\eta)$.
The same argument applies at $k$.
If $j>m-2$, adding cell $j$ leaves the retained coordinates unchanged, but $R_i$ still drops by $\zeta$.
This suffices since $J_{i j^*}\leq1$, $l\geq C$ and $\ell'$ is decreasing in the unrestricted case.

Increasing the output potentials in~\eqref{short:lower:matrix} to $e^{\tau(R_i-\delta_i)}$ and $e^{\tau(R_j-\delta_j)}$ makes the condition stronger.
Using $e^{\tau u}-e^{\tau v}=\tau e^{\tau(u+v)/2}\sigma_\tau(u-v)$ in~\eqref{short:lower:discrete} and cancelling the common exponential gives the sufficient condition
\begin{equation}\label{short:lower:det}
 \sigma_\tau(R_j-R_i)\,\sigma_\tau(R_j-R_i+\delta_i-\delta_j)
 \leq\Delta^2\sigma_\tau(\delta_i)\sigma_\tau(\delta_j).
\end{equation}
The first factor is controlled by~\eqref{short:lower:cone} since $R_j-R_i=F_{j^*}-F_i$.
For the second we need an error that vanishes with $z$.
Exchanging $x_i$ and $x_{j^*}$ exchanges $J_{i j^*}$ and $J_{j^* i}$, so their difference is $O(z/\rho)$ by \cref{short:analytic}.
Also $|\ell'(l)-\ell'(k)|\leq 2z/L$ by integrating $|\ell''|\leq2\ell'/L$.
Thus $|\delta_i-\delta_j|=O(z/(\rho L))$.
The same exchange gives $|R_j-R_i|\leq az$, where $\tau a\leq1$ for both choices in \cref{short:analytic}.
Since $\sigma_\tau'(u)=\cosh(\tau u/2)$, the two factors in~\eqref{short:lower:det} differ by $O(z\cosh(z/2)/(\rho L))=o(\eta)\sigma(z)$.
Indeed $z\coth(z/2)\leq z+2\leq2\Lambda+2$ and $1/(\rho L)=\Lambda^{-5}$.

For $e=0$ or $e=\delta_i-\delta_j$ we now obtain
\[
\begin{aligned}
 |\sigma_\tau(R_j-R_i+e)|
 &\overset{\mathrm{(i)}}{\leq}\sigma(z)\left(\sqrt{J_{i j^*}J_{j^* i}}+\eta/2\right)\\
 &\overset{\mathrm{(ii)}}{\leq}(l-k)\sqrt{\delta_i\delta_j}
 \overset{\mathrm{(iii)}}{\leq}\Delta\sqrt{\sigma_\tau(\delta_i)\sigma_\tau(\delta_j)} .
\end{aligned}
\]
In (i) we use~\eqref{short:lower:cone} and absorb both $O(\rho)$ and the preceding error into $\eta/2$.
In (ii) we use~\eqref{short:mobius} and $\sqrt{uv}+\eta/2\leq\sqrt{(u+\eta/2)(v+\eta/2)}$ for $u,v\geq0$.
In (iii) we use $l-k\leq\Delta$ and $\sigma_\tau(u)\geq u$ for $u\geq0$.
Multiplying the two bounds proves~\eqref{short:lower:det}.
\end{proof}

\subsection{Fidelity bounds}\label[appendix]{short:proofs:fidelity}

\begin{proof}[Proof of \cref{short:lower:theorem}]
In both cases $m=n/d+O(1)$ and the corrections in~\eqref{short:lower:exponential} are $O(1)$ since $\eta mT=O(1)$ and $n\zeta\leq2nH/C^2\leq2$.
The signed mark at the root has count one, so $\ell(1)\leq2/L$ and~\eqref{short:lower:range} gives $P_{\varnothing^-,\varnothing}\leq\exp\{\tau[2(m-1)+O(1)]\}$.
For a clean exact flow the terminal mark has coordinate $T=\ell(d)$, so its potential is at least $\exp\{\tau[aT-B-2(m-1)-O(1)]\}$.
By \cref{short:lower:transfer} it follows that $aT-B\leq4(m-1)+O(1)$.
Take $a=1/(1+\tau)$ and $B=0$ and let $\tau\downarrow0$.
Since $T=2\Lambda-O(\ln\Lambda)$, this gives the clean lower bound.

For unrestricted memory, fix a final parent $\alpha$.
In the following sums $\beta$ runs over $\mathcal C_\alpha$ and $i$ labels the mark $\beta/\alpha$.
Factoring out the potential at coordinate $T$ in~\eqref{short:lower:range} gives
\[
 \sum_\beta\frac{w^+_{\alpha\to\beta}}{P_{\alpha\beta}}
 \leq e^{\tau[2(m-1)-aT+B+O(1)]}
 \sum_\beta w^+_{\alpha\to\beta} e^{\tau a(T-x_{i^*})}.
\]
By~\eqref{short:lower:coords}, $e^{T-\ell(k)}=(L+d)(H+k)/((L+k)(H+d))\leq1+H/k$ for $k>0$.
It follows that
\[
 \sum_\beta w^+_{\alpha\to\beta} e^{\tau a(T-x_{i^*})}
 \overset{\mathrm{(i)}}{\leq}1+\tau H\sum_\beta\frac{w^+_{\alpha\to\beta}}{c_{i^*}}
 \overset{\mathrm{(ii)}}{\leq}1+\tau H\left(\frac md+\frac1C\right)
 \overset{\mathrm{(iii)}}{=}1+O(\tau).
\]
In (i) we use $(1+u)^{\tau a}\leq1+\tau u$ for $u\geq0$, since $\tau a\leq1$ and $a\leq1$, and the weights sum to at most one.
In (ii) each of the at most $m$ retained labels contributes at most $1/d$ by~\eqref{short:cuts:weyl}, and the remaining labels share a count at least $C$.
In (iii) we use $m=O(\Lambda)$, $H=d/\Lambda^3$ and $C=d/\Lambda$.

Multiplying by the root bound in~\eqref{short:lower:criterion} gives~\eqref{short:lower:strong}, since $T=\Lambda-O(\ln\Lambda)$.
For fidelity one, take logarithms, divide by $\tau$ and again let $\tau\downarrow0$ with $a=1/(1+\tau)$ and $B=0$.
\end{proof}

\end{document}